\documentclass[preprint,12pt]{elsarticle}
\usepackage[a4paper,margin=26mm,headheight=14pt]{geometry}
\usepackage[T1]{fontenc}
\usepackage{amsmath,amssymb,amsthm}
\usepackage{newtxtext}
\usepackage[varvw]{newtxmath}
\usepackage{graphicx}
\usepackage{tikz}
\usepackage{array,longtable}
\usepackage{algorithm}
\usepackage{caption}
\usepackage{float}
\usepackage{booktabs}
\usepackage{enumitem}
\usepackage{needspace}
\usepackage{url}
\usepackage[final]{microtype}
\providecommand{\Description}[1]{}

\theoremstyle{plain}
\newtheorem{paperlemma}{Lemma}
\newtheorem{papertheorem}{Theorem}
\newtheorem{paperproposition}{Proposition}
\theoremstyle{definition}

\newlength{\algindent}
\newcommand{\AlgorithmLine}[4]{%
  \par\noindent\makebox[1.8em][r]{#1:\ }%
  \hspace*{#2\algindent}%
  \begin{minipage}[t]{\dimexpr\linewidth-1.8em-#2\algindent\relax}%
    \raggedright #3\if\relax\detokenize{#4}\relax\else\quad #4\fi%
  \end{minipage}\par}

\allowdisplaybreaks[1]

\newcommand{\ClaimSpace}{\par\medskip}

\newenvironment{breakablealgorithm}{%
  \par\medskip\noindent\hrule\smallskip
}{%
  \par\smallskip\noindent\hrule\medskip
}

\begin{document}
\begin{frontmatter}
\title{Approximation Algorithms for Weighted Dial-a-Ride}
\author[hdu]{Junhui Ye}
\author[hdu]{Yong Chen\corref{corresponding}}
\ead{chenyong@hdu.edu.cn}
\author[tdu]{Zhi-Zhong Chen}
\cortext[corresponding]{Corresponding author.}
\address[hdu]{Hangzhou Dianzi University, Hangzhou, China}
\address[tdu]{Tokyo Denki University, Saitama, Japan}
\begin{abstract}
We study offline maximum-revenue Dial-a-Ride with one unit-capacity server, a common deadline, and arbitrary nonnegative request revenues. Anthony et al. (ATMOS 2024) established a factor-5 performance bound for Segmented Best Path on metric instances with nonuniform revenues and a deadline of at least twice the largest travel time, corresponding to a $1/5$ revenue guarantee. For symmetric travel networks, we give a deterministic $(1-e^{-1/2}-\varepsilon)$-approximation for every fixed $\varepsilon>0$, improving that guarantee on the common metric setting without the deadline restriction. The result also applies when direct travel times violate the triangle inequality and accommodates both prescribed pickup-to-delivery service and shortest-path loaded detours. Our CONFIGURATION algorithm combines skeleton enumeration, a joint preflow relaxation, rooted-tree decomposition, and bounded-excess configurations. For uniform travel times, WEIGHTED-TWOCHAIN achieves a $2/3$ approximation with arbitrary nonnegative revenues using maximum-weight matching. Finally, we prove that no deterministic polynomial-time algorithm can attain a ratio strictly greater than $823/824$, unless $P=NP$, even with uniform travel times and unit revenues.
\end{abstract}
\end{frontmatter}
\section{Introduction}\label{sec:intro}

In offline time-limited Dial-a-Ride, a single server must choose which pickup-and-delivery requests to complete before a common deadline. When requests earn different revenues, the objective is not to maximize the number served but the total revenue earned. A high-revenue request may be expensive to reach or to serve, while several less valuable requests may form a chain that can be completed with little empty travel. Decisions must therefore balance the values of requests against the travel time and opportunities lost by serving them. We study this tradeoff with arbitrary nonnegative rational revenues, one server that completes each delivery before the next pickup, and no individual release times or time windows.

\subsection*{Previous work and motivation}

Anthony et al.~\cite{ref12} analyzed Segmented Best Path (SBP) for offline time-limited Dial-a-Ride with nonuniform revenues. Their Theorem~2 gives a factor-5 performance bound on metric instances when $T\ge 2t_{\max}$, where $t_{\max}$ is the maximum travel time between locations. Equivalently, SBP earns at least one fifth of the optimum revenue under these assumptions. Their input framework also considers nonmetric instances, but the quoted theorem is stated for metric travel times. In addition, SBP selects a maximum-revenue sequence within each time segment; the result is a performance guarantee and does not, by itself, establish a polynomial-time algorithm for that selection subroutine. Our goal is a polynomial-time approximation with a stronger guarantee for symmetric travel times, without requiring $T\ge2t_{\max}$.

For the uniform metric with unit revenues, Anthony et al.~\cite{ref3,ref1} investigated time-limited Dial-a-Ride; the TWOCHAIN algorithm achieves a $2/3$ approximation~\cite{ref1}. Their results also motivate treating nonuniform revenues explicitly: a greedy rule that repeatedly selects a remaining request of maximum revenue admits a $1/2$ guarantee in the weighted uniform setting~\cite{ref1}. Separately, revenue maximization has been studied in online Dial-a-Ride~\cite{ref4,ref5}. We address the offline setting, where the requests are known before planning begins, and the algorithm can coordinate decisions across the full deadline.

Our physical travel times are symmetric and nonnegative, but need not satisfy the triangle inequality. Empty repositioning can follow shortest paths. Each request may have a prescribed service duration at least the shortest-path distance between its pickup and delivery locations; this unifies direct pickup-to-delivery service and service using shortest loaded detours. The interpretations coincide for metric direct travel times. Consequently, on the metric instances covered by the factor-5 result of Anthony et al., our general approximation improves the revenue fraction from $1/5$ to $1-e^{-1/2}-\varepsilon$, for sufficiently small fixed $\varepsilon$.

\subsection*{Our contributions}

Our first and principal result is a deterministic polynomial-time $(1-e^{-1/2}-\varepsilon)$-approximation for every fixed $\varepsilon>0$ in the symmetric travel model just described. The guarantee holds for arbitrary nonnegative revenues and service durations satisfying the shortest-distance lower bound. In particular, it covers both direct-service and loaded-detour interpretations; it does not require the original direct-edge times to satisfy the triangle inequality. Parallel requests, requests starting at the origin, and requests with coinciding endpoints are allowed. The limiting guarantee is $1-e^{-1/2}\approx0.39347$ as the fixed accuracy parameter tends to zero. Polynomial running time is obtained for each fixed $\varepsilon$, although its exponent grows substantially as $\varepsilon$ becomes smaller.

Our second result exploits the additional structure of the uniform metric. For requests with distinct pickup and delivery locations, \textsc{WEIGHTED-TWOCHAIN} achieves a $2/3$ approximation for arbitrary nonnegative revenues. The algorithm uses maximum-weight perfect matching to select compatible pairs of requests and singletons, together with a short enumeration to handle requests starting at the origin. It also permits multiple individually identified requests with the same ordered endpoints. This improves on the $1/2$ guarantee of the maximum-revenue greedy rule discussed in~\cite{ref1}. The uniform guarantee is substantially stronger than the general one because each served request has the same unit duration.

We also include an inapproximability result for the uniform, unit-revenue subclass. Assuming $P\ne NP$, no deterministic polynomial-time algorithm can guarantee a ratio strictly exceeding $823/824$. The reduction passes from a gap version of asymmetric traveling salesman to a directed path-cover separation and then to a Dial-a-Ride instance. Because the hard instances have uniform times and unit revenues, the lower bound also applies to the broader weighted models.

\subsection*{Summary of results}

The following table summarizes the assumptions and guarantees. Direct service uses
the prescribed edge, whereas loaded detours may use shortest paths;
the conventions agree for metric direct travel times.

\begin{center}
\small
\begin{tabular}{@{}p{.28\linewidth}p{.29\linewidth}p{.33\linewidth}@{}}
\toprule
Setting & Request service & Guarantee \\
\midrule
General symmetric travel times; arbitrary nonnegative revenues
 & Direct service or loaded shortest-path detours
 & $1-e^{-1/2}-\varepsilon$ for each fixed $\varepsilon>0$ (CONFIGURATION) \\
Uniform travel times; arbitrary nonnegative revenues; distinct endpoints
 & Each service takes one unit
 & $2/3$ (WEIGHTED-TWOCHAIN) \\
Uniform travel times; unit revenues; distinct endpoints
 & Each service takes one unit
 & No deterministic PTAS unless $P=NP$; explicit $823/824$ inapproximability threshold \\
\bottomrule
\end{tabular}
\end{center}

Both algorithms allow parallel requests and pickups at the server origin;
the general model additionally permits coincident request endpoints.

\subsection*{Technical overview}

The general algorithm, \textsc{CONFIGURATION}, addresses the interaction of revenue, time, and repeated appearances of the same request. It begins by guessing a constant-size \emph{skeleton} consisting of a few requests that must be served in a prescribed order, together with endpoint locations for intervening route intervals. This partitions the remaining time horizon into intervals with specified endpoints and time budgets. For each guessed skeleton and budget allocation, a joint linear program assigns fractional request coverage across the intervals. In the analysis, we show that one of these guesses retains nearly all the optimum revenue: only a few particularly expensive intervals of the comparison route need to be discarded. Its global coverage constraints prevent a single request from earning independent fractional credit in several intervals.

For each interval, the LP's directed-preflow solution is decomposed into a weighted family of rooted trees using a published arborescence-packing theorem~\cite{ref6}. A tree traversal is then partitioned into executable \emph{configurations}, meaning short request sequences with controlled excess travel time relative to an empty trip between the interval endpoints. The proof requires only the triangle inequality for shortest-path distances and the condition that a request's prescribed service duration is no smaller than that distance. Randomly selecting configurations across intervals gives a convenient way to analyze coverage and the probability that the total time exceeds the budget. A request-by-request coverage calculation avoids counting any request twice, and a conditional overflow estimate controls the expected lost revenue. The algorithm is deterministic: because the number of intervals depends only on the fixed accuracy parameter, it enumerates the possible configuration combinations instead of making random choices. This argument yields the factor $1-e^{-1/2}-\varepsilon$. 

The weighted uniform algorithm uses a different and simpler idea. Represent each request by a vertex of a compatibility graph. A compatible pair consists of two requests that can be served consecutively without an intervening empty journey. Matching edges represent selected pairs, and auxiliary vertices permit single requests or discarded requests. In an optimal schedule, grouping requests by their positions modulo three and omitting the least valuable residue class leaves blocks of at most two requests with at least two-thirds of the original revenue. The matching formulation finds an equally valuable selection within the permitted time budget. A separately enumerated initial block handles the possibility that the first request begins at the origin and needs no entry journey.

Finally, the hardness reduction shows that uniformity does not make the underlying optimization problem computationally trivial. Its counting argument relates the number of requests served within a deadline to the minimum number of directed paths needed to cover a graph; the detailed reduction is given in the appendix.

\subsection*{Organization}

Section~\ref{sec:model} defines the two-graph model and both service conventions. Section~\ref{sec:algorithm} develops CONFIGURATION and proves its approximation bound. Sections~\ref{sec:4} and~\ref{sec:5} present and analyze WEIGHTED-TWOCHAIN. Section~\ref{sec:8} establishes the inapproximability result, with a direct quantitative ATSP gap, path-cover transfer, and self-contained Dial-a-Ride reduction in \ref{app:hardness}. \ref{app:configuration-example} gives worked examples of CONFIGURATION.

\section{Problem model}\label{sec:model}

There are two kinds of movement in a Dial-a-Ride schedule: the vehicle may travel empty to the next pickup location, and it
may travel loaded while fulfilling a request. We first specify the physical
travel times and then specify the requests and the time needed to serve them.

\subsection{Physical travel and request identities}

We distinguish the physical travel graph from the request multigraph. Let $G=(V,E)$ be an undirected complete graph with finite symmetric nonnegative rational direct-edge times $\ell_{uv}=\ell_{vu}$ and $\ell_{uu}=0$. The edge times need not satisfy the triangle inequality. Let $d_{uv}$ denote the shortest-path distance in $G$, so $d_{uv}\le\ell_{uv}$ and $d$ satisfies the triangle inequality. An empty vehicle may travel along shortest paths. Throughout, a \emph{travel vertex} is a physical location, whereas a \emph{request node} in an auxiliary graph represents an individually identified request.

Let $D=(V,S)$ be a directed request multigraph. Each arc $\alpha\in S$ is an individually identified request with source $s_\alpha$, destination $f_\alpha$, and nonnegative rational revenue $w_\alpha$. Parallel arcs and requests with $s_\alpha=f_\alpha$ are permitted. We reserve $n=|V|$ and $m=|E|$ for the numbers of vertices and edges of the physical travel graph, and write $n_{\mathrm{req}}=|S|$ for the number of request identities (counting parallel requests separately).

\subsection{Service conventions and feasible schedules}

For each request let $\sigma_\alpha$ be its prescribed nonnegative rational
\emph{service duration}, satisfying
\begin{equation}\label{eq:model-bound}
\sigma_\alpha\ge d_{s_\alpha f_\alpha}.
\end{equation}
Two natural interpretations fit this model. In the \emph{direct-service model}, the vehicle traverses the prescribed direct edge while carrying request $\alpha$, so $\sigma_\alpha=\ell_{s_\alpha f_\alpha}$. In the \emph{detour-allowed model}, it may use a shortest path while carrying $\alpha$, so $\sigma_\alpha=d_{s_\alpha f_\alpha}$. We prove one approximation guarantee for both interpretations. Under metric
direct-edge times, $\ell=d$, and they coincide. More generally, the
analysis uses only the existence of a permitted way to complete request
$\alpha$ in $\sigma_\alpha$ time units and the lower bound in
\eqref{eq:model-bound}.

All requests are known at time zero. One server begins at $o\in V$, carries at most one request at a time, completes a delivery before the next pickup, and has a common rational deadline $T>0$. No individual time windows, intermediate pickup requirements, or return-to-origin condition are imposed. Passing an endpoint does not serve a request. Each request identity contributes revenue at most once. Because no request has an individual time window, there is no advantage
to inserting idle time or taking a longer empty route. Consequently, a
specified service order can be evaluated directly from the shortest empty
travel times and the prescribed loaded-service durations.

A sequence $P=(\alpha_1,\ldots,\alpha_q)$ of distinct request identities has minimum duration
\begin{equation}\label{eq:dur}
\operatorname{dur}(P)=d_{o s_{\alpha_1}}+\sum_{k=1}^{q}\sigma_{\alpha_k}+\sum_{k=1}^{q-1}d_{f_{\alpha_k}s_{\alpha_{k+1}}},
\end{equation}
where the empty sequence has zero duration. For any set or sequence $P$
of distinct requests, let $w(P):=\sum_{\alpha\in P}w_\alpha$, where membership
in a sequence means occurrence in that sequence. We write $\mathrm{OPT}$
for an optimal service sequence and $\mathrm{ALG}$ for the algorithm's
current or final feasible sequence. Write $W^*$ for the maximum revenue of a feasible schedule, and $W$ for the algorithm's revenue. The symbol $\mathcal L$ denotes the total bit length of the rational input.
A sequence is feasible if and only if its minimum duration is at most $T$;
its revenue is the sum of its requests' revenues. We use \emph{metric travel
times} for the special case $\ell=d$, not for the general direct-edge input.

For ease of reference, the notation used throughout the paper is summarized
below. The auxiliary graphs below have request nodes rather than travel vertices.
\begin{center}
\small
\begin{tabular}{@{}p{.22\linewidth}p{.70\linewidth}@{}}
\toprule
Symbol & Interpretation \\
\midrule
$G=(V,E)$, $\ell_{uv}$, $d_{uv}$ & Physical travel graph; direct-edge times; shortest empty-travel distances \\
$D=(V,S)$, $\alpha$ & Directed multigraph of requests; one identified request (arc) \\
$n,m,n_{\mathrm{req}}$ & Number of travel vertices, travel edges, and request identities, respectively \\
$s_\alpha$, $f_\alpha$ & Pickup and delivery locations of request $\alpha$ \\
$\sigma_\alpha$, $w_\alpha$ & Prescribed duration and revenue of request $\alpha$ \\
$o$, $T$ & Server origin and common deadline \\
$\operatorname{dur}(P)$, $W^*$ & Minimum duration of a service order; optimum total revenue \\
\bottomrule
\end{tabular}
\end{center}

\paragraph{Service legs and empty drives}
A \emph{service leg} is the portion of a route from the pickup location
$s_\alpha$ to the delivery location $f_\alpha$ while completing one
request $\alpha$; its duration is $\sigma_\alpha$. An \emph{empty drive}
is vehicle movement with no request being served, usually between the end
of one service leg and the pickup for the next. Both types of travel
count toward the deadline. Later, a skeleton will retain certain service
legs exactly and replace the intervening portions of the route by
\emph{optional intervals}, each having fixed endpoints but an unspecified
internal service order.

All geometric estimates below use shortest-path distances $d$ and
$\sigma_\alpha\ge d_{s_\alpha f_\alpha}$; they do not assume that
the original edge lengths $\ell$ satisfy the triangle inequality.
For example, if an algorithmic route contains two copies of the same
request identity, it may earn the revenue only once. On the second
occurrence, the vehicle can travel empty from that request's pickup to
its delivery in time $d_{s_\alpha f_\alpha}\le\sigma_\alpha$,
without altering the endpoints of that part of the route. Thus the
second copy can be removed as a \emph{service} without increasing the
route duration or losing any additional revenue.
\section{The CONFIGURATION Algorithm}\label{sec:algorithm}

We now consider the general model from Section~\ref{sec:model}.
CONFIGURATION first reserves a few important service legs and fixes
locations at which the remaining route is divided into optional
intervals. The algorithm then uses a joint LP to find promising requests
for those intervals and converts the fractional solution into a finite
collection of executable alternatives. We introduce these objects in
that order.

\subsection{Accuracy parameters}

Write $\rho_0=1-e^{-1/2}$. For a requested accuracy $0<\varepsilon<\rho_0$, choose the fixed rational parameter
\[
\theta=\frac{1}{\max\{20,\lceil3/(2\varepsilon)\rceil\}}.
\]
Thus $0<\theta\le1/20$, $3\theta/2\le\varepsilon$, and $\theta=\Theta(\varepsilon)$ as $\varepsilon\to0$. We describe and analyze the algorithm for any fixed rational $0<\theta\le1/20$.

The following constants control different parts of the construction: $\eta$ determines which high-revenue requests must be fixed in the skeleton, $\delta$ limits each interval budget, $K$ controls the maximum excess of a configuration, and $\chi$ is the probability scaling factor, used only to convert configuration weights into selection probabilities in the analysis. We choose them together so that both the lost skeleton revenue and the probability of budget overflow are small:

\begin{equation}\label{eq:accuracy_parameters}
\begin{gathered}
K=\left\lceil\frac1\theta\right\rceil,\qquad
L=\left\lceil\log_2\frac1\theta\right\rceil,\\
\delta=\frac{\theta^2}{32(K+1)L},\qquad
\eta=\frac{\theta\delta}{2},\qquad
\chi=\frac{1-\theta}{2(1+1/K)(1+\theta\delta)}.
\end{gathered}
\end{equation}

\subsection{Skeletons: the fixed part of the route}

The approximation analysis will distinguish requests with revenue greater than $\eta W^*$, where $W^*$ is unknown to the algorithm. The algorithm does not identify these requests: it enumerates all bounded-size ordered choices, and the analysis selects a branch containing them. The term \emph{forced} means fixed within an enumerated branch, not mandatory in the original instance. The intervals between these services will later be filled by the LP-based construction. Formally, a skeleton is a route template starting at $o$. Its forced requests are \emph{ordered, distinct} request identities; $H$ denotes their underlying set. Between forced requests (and before the first or after the last), the template may have optional intervals, numbered $j=1,\ldots,J$, with ordered physical endpoints $(u_j,v_j)$. The endpoint of one piece is the starting point of the next, so that the pieces form a continuous route. Several optional intervals may occur consecutively. All endpoints belong to $\{o\}\cup\{s_\alpha,f_\alpha:\alpha\in S\}$ and may repeat. A forced request is served for exactly $\sigma_\alpha$ time units; an optional interval is filled by a sequence of nonforced requests or by empty travel. A template with no forced services is also allowed. We enumerate all such templates with
$|H|\le\lceil1/\eta\rceil-1$ and
$J\le\lfloor1/\eta\rfloor+1$, including the empty route.

\subsection{Baseline time, excess time, and the budget grid}

The key accounting device is \emph{excess time}: an optional interval
with endpoints $u_j,v_j$ would take $t_j^{\mathrm{base}}=d_{u_jv_j}$ time with no additional
requests, and every extra service can only increase that duration. We
measure the extra time above $t_j^{\mathrm{base}}$, rather than measuring the entire
interval duration, so that the remaining global time budget can be
allocated among the intervals without charging the baseline travel twice.

To determine how much time is available for additional requests, first consider the route that performs the forced services and uses shortest empty travel between the endpoints of each optional interval. This is the \emph{baseline route}. For a fixed skeleton, define the \emph{interval baseline duration} $t_j^{\mathrm{base}}:=d_{u_jv_j}$, the forced revenue $W_H:=\sum_{\alpha\in H}w_\alpha$, and the \emph{total remaining time} $T_{\mathrm{rem}}$ by

\[
\begin{gathered}
T_{\mathrm{base}}=\sum_{j=1}^{J}t_j^{\mathrm{base}}+\sum_{\alpha\in H}\sigma_\alpha, \\
T_{\mathrm{rem}}=T-T_{\mathrm{base}}.
\end{gathered}
\]

Here $T_{\mathrm{base}}$ is the duration of the baseline route, while
$T_{\mathrm{rem}}$ is the \emph{global} slack available for all optional
intervals together. The quantity $B_j$ introduced below is an \emph{allocated
excess budget} for interval $j$; it differs from the baseline duration
$t_j^{\mathrm{base}}$. For any interval service order
$P_j$, write its \emph{excess} as
\[
\operatorname{exc}_j(P_j)
=\operatorname{dur}_{u_j\to v_j}(P_j)-t_j^{\mathrm{base}},
\]
where, for a nonempty order $P_j=(\alpha_1,\ldots,\alpha_t)$,
\[
\operatorname{dur}_{u_j\to v_j}(P_j)=
 d_{u_js_{\alpha_1}}+\sum_{i=1}^t\sigma_{\alpha_i}
 +\sum_{i=1}^{t-1}d_{f_{\alpha_i}s_{\alpha_{i+1}}}+d_{f_{\alpha_t}v_j}.
\]
For an empty order this duration is $d_{u_jv_j}$. Thus it includes
all loaded services and all necessary empty travel, including the trips
at both ends. The shortest-path triangle inequality and
\eqref{eq:model-bound} imply $\operatorname{exc}_j(P_j)\ge0$.

Discard a skeleton if $T_{\mathrm{rem}}<0$. If $J=0$,
its forced requests $(\alpha_1,\ldots,\alpha_h)$, when nonempty,
satisfy $s_{\alpha_1}=o$ and $f_{\alpha_i}=s_{\alpha_{i+1}}$
for $1\le i<h$ by the continuity condition. Since
$T_{\mathrm{rem}}=T-\sum_{\alpha\in H}\sigma_\alpha\ge0$,
the forced route is feasible; compare its revenue with the best route
found so far. If $J>0$, distribute the residual time among the optional intervals. The grid below makes this allocation finite while allowing a small rounding increase in its sum. If $T_{\mathrm{rem}}>0$, put $g=\theta\delta T_{\mathrm{rem}}/J$ and enumerate all budget vectors $(B_1,\ldots,B_J)$ satisfying

\begin{equation}
\begin{gathered}
B_j\in g\mathbb Z_{\ge0}, \\
0\le B_j\le2\delta T_{\mathrm{rem}}, \\
\sum_{j=1}^{J}B_j\le(1+\theta\delta)T_{\mathrm{rem}}.
\end{gathered}
\label{eq:conf_grid}
\end{equation}

Rounding each comparison excess $e_j$ up to a grid point increases the
sum by at most $Jg=\theta\delta T_{\mathrm{rem}}$.

The per-interval bound $B_j\le2\delta T_{\mathrm{rem}}$ controls the scale of the configurations constructed later, and the bound on $\sum_jB_j$ limits the total rounded budget. A vector $B=(B_1,\ldots,B_J)$ is called a \emph{budget allocation}. The value $B_j$ constrains the interval LP and the construction of its candidates; it is not a hard upper bound on the excess of every configuration. Lemma~\ref{lem:configurations} guarantees only that its excess is at most $(K+1)B_j$, rather than $B_j$. The final selection must instead satisfy the global excess test $\sum_j\xi_{C_j}\le T_{\mathrm{rem}}$, where $C_j$ is the configuration chosen for interval $j$ and $\xi_{C_j}$ is its excess.

If $T_{\mathrm{rem}}=0$, use the single vector $B_j=0$ for every $j$. Zero coordinates are also permitted when $T_{\mathrm{rem}}>0$. The baseline and residual budget are fixed for a skeleton and are not recomputed when an interval is assigned zero budget. We call a skeleton together with one of its enumerated budget vectors a \emph{branch}. When $J=0$, the budget vector is empty.

\subsection{Admissible requests and interval auxiliary graphs}

The interval LP should consider only requests that could fit there individually: any feasible interval route containing a request can be shortened to that single service without increasing its duration, by the triangle inequality and the service-time lower bound. We therefore call a request \emph{admissible} for interval $j$ when serving it alone between the prescribed endpoints adds at most $B_j$ time units beyond the direct empty trip. Thus the set of admissible nonforced requests is

\[
S_j=\left\{\alpha\in S\setminus H:\Delta_\alpha^j:=d_{u_js_\alpha}+\sigma_\alpha+d_{f_\alpha v_j}-t_j^{\mathrm{base}}\le B_j\right\}.
\]

The triangle inequality for $d$ and
$\sigma_\alpha\ge d_{s_\alpha f_\alpha}$ give
$\Delta_\alpha^j\ge0$.

To describe a whole service order by a directed path, construct an
\emph{auxiliary request-node graph} with one node for each request in $S_j$, a formal root $o_j$ located at $u_j$, and a formal terminal $v_j^\dagger$ located at $v_j$. The two formal nodes are distinct even if their physical locations agree. No arc enters $o_j$ and no arc leaves $v_j^\dagger$. The available arcs and their costs are

\[
\begin{aligned} c^j_{o_j\alpha}&=d_{u_js_\alpha}+\sigma_\alpha,& c^j_{\alpha\beta}&=d_{f_\alpha s_\beta}+\sigma_\beta\quad(\alpha\ne\beta),\\ c^j_{\alpha v_j^\dagger}&=d_{f_\alpha v_j},& c^j_{o_jv_j^\dagger}&=t_j^{\mathrm{base}}.\end{aligned}
\]

The arc from $o_j$ to a request includes the empty drive to its pickup
and the full service of that request. An arc between requests includes
empty travel from the first delivery to the second pickup and the service
of the second request. An arc entering $v_j^\dagger$ represents the final
empty drive to the interval endpoint, while $o_j\to v_j^\dagger$ is the
option of serving no requests at all. 
Write $N_j$ and $A_j$ for the auxiliary node and arc sets. For a subset $Q\subseteq N_j$, $\delta_j^-(Q)$ and $\delta_j^+(Q)$ denote the auxiliary arcs entering and leaving $Q$; for a single node we omit braces. These cuts are in the \emph{auxiliary request-node graph}, not in the physical travel graph.

\subsection{The joint preflow linear program}

\paragraph{The joint relaxation}
An individual interval can be analyzed using fractional routes, but
solving independent revenue-maximizing relaxations for different intervals
could give full credit to the \emph{same request} in several places.
The LP is therefore \emph{joint}: its per-interval constraints model
feasible rooted connectivity and time, while a final set of constraints
limits each request's total fractional coverage over all intervals.

\paragraph{Variables and objective}
For an interval $j$ and auxiliary arc $e\in A_j$, $x_e^j$ represents
fractional use of that arc. For an admissible request $\alpha\in S_j$,
$z_\alpha^j$ is the fractional revenue coverage assigned to $\alpha$ in
interval $j$. For an arc set $F\subseteq A_j$, set
$x^j(F)=\sum_{e\in F}x_e^j$. For a request node
$q=\alpha$, let $\widehat z_q^j=z_\alpha^j$; for the formal
terminal $q=v_j^\dagger$, let $\widehat z_q^j=1$. The terminal requires coverage one because every interval route reaches it.
The objective maximizes total fractional revenue of nonforced requests.
Write $U$ for the optimal objective value of this LP (for the fixed
skeleton and budget vector):
\[
\max\quad \sum_{j=1}^{J}\sum_{\alpha\in S_j}
                    w_\alpha z_\alpha^j.
\]
The forced requests' revenue $W_H$ is already secured by the skeleton and
is not counted in $U$.

\paragraph{Constraints of the joint LP}
For every interval $j$, impose
\begin{subequations}\label{eq:conf_joint_lp}
\begin{align}
 x^j(\delta_j^+(o_j))&=1,
     &&\text{(root normalization)}\label{eq:conf_lp_root}\\
 x^j(\delta_j^-(q))&\ge x^j(\delta_j^+(q)),
     &&q\in N_j\setminus\{o_j\},\label{eq:conf_lp_preflow}\\
 x^j(\delta_j^-(Q))&\ge\widehat z_q^j,
     &&q\in Q\subseteq N_j\setminus\{o_j\},\label{eq:conf_lp_cut}\\
 \sum_{e\in A_j}c_e^jx_e^j&\le t_j^{\mathrm{base}}+B_j,
     &&\text{(interval time)}\label{eq:conf_lp_time}\\
 0\le x_e^j&\le1,
     &&e\in A_j,\label{eq:conf_lp_xbound}\\
 0\le z_\alpha^j&\le1,
     &&\alpha\in S_j.\label{eq:conf_lp_zbound}
\end{align}
\end{subequations}
Across all intervals, impose the additional constraints
\begin{equation}\label{eq:conf_lp_global}
\sum_{j:\alpha\in S_j}z_\alpha^j\le1
   \qquad(\alpha\in S\setminus H).
\end{equation}

A useful way to interpret the formulation is to start from a genuine
root-to-terminal path of cost at most $t_j^{\mathrm{base}}+B_j$. Set its
arc values and the coverage of its visited requests to one, and all
other arc values and request coverages to zero. This assignment satisfies
all interval constraints. The LP permits fractional values for optimization and decomposition.

The constraints have the following meanings.

\begin{enumerate}[leftmargin=*,itemsep=3pt]
\item \emph{Root normalization} \eqref{eq:conf_lp_root} assigns one unit
of total fractional outgoing arc usage to the interval root. It normalizes the subsequent rooted-tree distribution.
\item \emph{Preflow} \eqref{eq:conf_lp_preflow} says that no nonroot
node may send out more fractional arc usage than it receives. In a
preflow, the difference between incoming and outgoing usage is allowed
to be nonnegative. This form permits decomposition by the tree-packing theorem.

\item \emph{Connectivity cuts} \eqref{eq:conf_lp_cut} say that every
set $Q$ containing a node $q$ but excluding the root must receive at
least $\widehat z_q^j$ units of fractional arc capacity. A request cannot
obtain coverage unless it is fractionally reachable from the root.
For the terminal, $\widehat z_q^j=1$ forces full fractional root
connectivity. 
\item \emph{Time budget} \eqref{eq:conf_lp_time} bounds the weighted
sum of fractional auxiliary arc costs by the interval's allowed duration,
its direct-travel baseline $t_j^{\mathrm{base}}$ plus its excess budget $B_j$.
\item \emph{Variable bounds} \eqref{eq:conf_lp_xbound}--\eqref{eq:conf_lp_zbound}
keep both fractional arc usage and fractional request coverage between
zero and one.
\item \emph{Cross-interval uniqueness} \eqref{eq:conf_lp_global}
prevents double counting: a request admissible in several intervals may
obtain coverage in several of them, but the sum of its coverages cannot
exceed one. Forced requests are absent from every $S_j$.
\end{enumerate}

\paragraph{Polynomial-size flow formulation}
The connectivity inequalities \eqref{eq:conf_lp_cut} are intuitive,
but they are indexed by exponentially many subsets $Q$. To implement
the same relaxation with polynomially many constraints, introduce for
each interval $j$ and each \emph{target} node
$q\in N_j\setminus\{o_j\}$ a separate nonnegative flow
$g^{j,q}$ on its auxiliary arcs. Its value is
$\widehat z_q^j$. For every such target require
\begin{equation}\label{eq:conf_joint_flows}
\begin{aligned}
 g^{j,q}(\delta_j^+(o_j))&=\widehat z_q^j,\\
 g^{j,q}(\delta_j^-(r))-g^{j,q}(\delta_j^+(r))
  &=\begin{cases}
      \widehat z_q^j,&r=q,\\
      0,&r\ne q,
    \end{cases}&&r\in N_j\setminus\{o_j\},\\
 0\le g_e^{j,q}&\le x_e^j&&e\in A_j.
\end{aligned}
\end{equation}
For an arc set $F$, the notation
$g^{j,q}(F)=\sum_{e\in F}g_e^{j,q}$ is analogous to $x^j(F)$.
The first equality sends $\widehat z_q^j$ units from the root, the
second conserves the target's flow at all intermediate nodes and absorbs
it at $q$, and the last bounds the amount of that \emph{one target's}
flow that can use each arc.

The target flows certify connectivity independently; in particular, there is no constraint
$\sum_q g_e^{j,q}\le x_e^j$: for example, in the auxiliary path
$o_j\to\alpha\to\beta\to v_j^\dagger$, the certificates for reaching
$\alpha$, $\beta$, and the terminal may all use the first arc at
value one when that arc has $x$-value one. They do not represent three
simultaneously transported commodities.

Summing a target flow's conservation equations over
a set $Q$ containing its target and excluding the root gives
\[
\widehat z_q^j
 =g^{j,q}(\delta_j^-(Q))-g^{j,q}(\delta_j^+(Q))
 \le x^j(\delta_j^-(Q)).
\]
Thus the flows imply the cut constraints. Conversely, if all these
cuts have capacity at least $\widehat z_q^j$, directed
max-flow/min-cut supplies a root-to-$q$ flow of that value within the
arc capacities $x^j$. Repeating this independently for each target
gives \eqref{eq:conf_joint_flows}. The two forms therefore have the same
feasible $(x,z)$-projections. The algorithm solves the polynomial-size
\emph{flow formulation}, not a linear program explicitly listing every cut.
Every enumerated skeleton with nonnegative remaining time and every
enumerated budget vector has a feasible LP: choose only the direct
root-to-terminal arc in each interval, with value one, and give all
request nodes coverage zero. The terminal flow uses that arc, and all
request-target flows are zero.

\subsection{From fractional preflows to executable choices}\label{sec:treechoices}

\paragraph{Role of rooted trees}
The LP gives fractional rooted connectivity, not one service order.
A published directed-preflow packing theorem
\cite[Theorem~3]{ref6} decomposes a fractional preflow into a weighted
family of rooted directed trees: the total weight of trees using any
arc is at most the fractional usage assigned to that arc.
An \emph{out-tree} here is a directed tree with one root and exactly
one directed root-to-node path for each node \emph{that it contains}.
It is \emph{not necessarily spanning}: different trees can omit
different request nodes. The packing's weights may be viewed as the
probabilities of trees in a finite distribution; their total is one.
Crucially, the fraction of the tree distribution containing a request
is at least that request's LP coverage, while the average tree-arc cost
is bounded by the LP's fractional time allowance.

\paragraph{Tree-packing theorem}
Fix an interval $j$ and write $r=o_j$. In the following minimum-cut notation only, we omit the superscript $j$.
For every auxiliary nonroot node $q$ let
\[
  \Lambda_q=\min_{q\in Q\subseteq N_j\setminus\{r\}}
          x^j(\delta_j^-(Q)).
\]
The cited preflow-packing theorem~\cite[Theorem~3]{ref6}, with
total tree weight one, produces finitely many possibly non-spanning rooted out-trees $F$
and nonnegative rational weights $\lambda_F$ satisfying
\[
\sum_F\lambda_F=1,\qquad
\sum_{F:e\in A(F)}\lambda_F\le x_e^j,
\qquad
\sum_{F:q\in V(F)}\lambda_F=\min\{1,\Lambda_q\}.
\]
Here $A(F)$ and $V(F)$ are the arc and node sets of $F$, respectively.
The LP cut inequalities imply $\Lambda_\alpha\ge z_\alpha^j$
for requests and $\Lambda_{v_j^\dagger}\ge1$ for the terminal.
Consequently every positive-weight tree contains the root and the
terminal, but it need not contain every admissible request node; in
particular it need not span $N_j$. More precisely, writing
\[
\kappa_\alpha^j:=\sum_{F:\alpha\in V(F)}\lambda_F,
\]
we have $z_\alpha^j\le\kappa_\alpha^j\le1$; equality with $z_\alpha^j$
is not required.

Apply the constructive packing theorem separately to each interval
$j$. Discard any trees of zero weight. To keep the number of
configurations small, reduce the tree family as follows. This operation
changes the tree weights, but preserves their sum and, for every arc
or node, the total weight of the trees containing it.

\paragraph{Reducing the number of positively weighted trees}
Put
\[
 q_0=n_{\mathrm{req}}^2+n_{\mathrm{req}}+1.
\]
For each interval put $m_j=|A_j|$. If there are $k=|S_j|$ request nodes,
there are $k(k-1)$ arcs between distinct requests, $k$ root-to-request
arcs, $k$ request-to-terminal arcs, and one root-to-terminal arc.
Hence $m_j=k^2+k+1\le q_0$.

It suffices to preserve the total weight of the trees containing each
arc. Indeed, for each nonroot node $v$, a tree containing $v$ has
exactly one incoming arc at $v$, and a tree omitting $v$ has none.
Writing $\mathbf1_{\{\cdot\}}$ for the indicator of a condition, we have
\[
 \mathbf1_{\{v\in V(F)\}}
 =\sum_{e\in\delta_j^-(v)}\mathbf1_{\{e\in A(F)\}}.
\]
Thus preserving the weighted arc sums also preserves the weighted node
sums. Applying this identity to the terminal, which belongs to every
positive-weight tree, shows that the sum of tree weights is preserved too.

Number the positive-weight trees $F_1,\ldots,F_p$, with weights
$\lambda_1,\ldots,\lambda_p$. Let $\mathbf b_i\in\{0,1\}^{m_j}$ be
the arc-incidence vector of $F_i$: its coordinate for $e$ is one
exactly when $F_i$ contains $e$. If $p>m_j$, these vectors are linearly
dependent, so there are coefficients $\gamma_i$, not all zero, with
$\sum_i\gamma_i\mathbf b_i=0$. Summing the coordinates corresponding to
arcs entering the terminal gives $\sum_i\gamma_i=0$; hence some
coefficients are positive and some negative. Set
\[
 t=\min_{i:\gamma_i>0}\frac{\lambda_i}{\gamma_i},
 \qquad \lambda_i'=\lambda_i-t\gamma_i.
\]
Every new weight is nonnegative: for $\gamma_i>0$ this follows from
the minimum defining $t$, and for $\gamma_i\le0$ the weight cannot
decrease. At least one new weight is zero. Moreover,
\[
 \sum_i\lambda_i'\mathbf b_i
 =\sum_i\lambda_i\mathbf b_i-t\sum_i\gamma_i\mathbf b_i
 =\sum_i\lambda_i\mathbf b_i.
\]
Delete zero-weight trees and repeat until at most $m_j\le q_0$ trees
remain. The operation preserves every required packing inequality and
node-weight equality, as well as the total weight one. No new tree is
created. Algorithm~\ref{alg:configuration} performs this reduction before
expansion; its polynomial bit complexity is justified in the proof of
Theorem~\ref{thm:runtime}.

Denote the reduced collection by $\mathcal F_j$, with weights still
written $\lambda_F$. Each of its trees has a unique \emph{spine},
namely its directed path from $o_j$ to $v_j^\dagger$.

\paragraph{Turning a tree into a walk}
A tree can branch, whereas our server can serve only one request at a
time. Starting at the root, traverse off-spine branches and return
empty to the branching point; finally follow the spine toward the
terminal. Moving down an arc that enters a request means traveling
empty to its pickup and then serving it. Moving back along a branch
means returning empty, not serving an already completed request again.
After recording the service order, replace the empty travel before,
between, and after its services by shortest empty paths with the same
endpoints. We call the resulting route the \emph{expanded route} and its
service sequence the \emph{expanded order}. This produces
one executable request order, ending at the prescribed terminal
location, that serves every request node of the tree exactly once.

\paragraph{Splitting tree traversals}
Although their \emph{average} excess is small, individual tree walks
may be too long for an interval. Let $\tau_\alpha$ denote the
completion time of request $\alpha$ within its expanded tree walk,
measured from the beginning of the interval. Put
\[
q_\alpha=\tau_\alpha-(d_{u_js_\alpha}+\sigma_\alpha).
\]
The second term is the earliest time at which $\alpha$ could be
completed if it were served first. Hence $q_\alpha$ measures the
additional delay caused by earlier services in the same walk.
The $q_\alpha$ values are nondecreasing along the request order.
To see this directly for consecutive services $\alpha,\beta$, notice
that $\tau_\beta=\tau_\alpha+d_{f_\alpha s_\beta}
+\sigma_\beta$ and hence
\[
q_\beta-q_\alpha
= d_{u_js_\alpha}+\sigma_\alpha
 +d_{f_\alpha s_\beta}-d_{u_js_\beta}\ge0.
\]
The last inequality follows from $\sigma_\alpha\ge
 d_{s_\alpha f_\alpha}$ and the triangle inequality.
When $B_j>0$, suppose the expanded walk serves requests in the order
$\alpha_1,\ldots,\alpha_t$. Start the first block at index $r=1$.
Choose its final index $s$ to be the \emph{largest} index at least
$r$ for which
\[
q_{\alpha_s}-q_{\alpha_r}\le KB_j.
\]
The block is $(\alpha_r,\ldots,\alpha_s)$. If $s<t$, begin the
next block at $r=s+1$ and apply the same rule; stop at $s=t$.
Because the $q$ values are nondecreasing, every chosen block satisfies
the threshold, and adding the next request to a nonfinal block would
violate it. 
A \emph{configuration} is a request order executed independently from
$u_j$ to $v_j$, including the entry and final empty drives. Its excess
$\xi_C$ is its duration minus $t_j^{\mathrm{base}}$. Write $\mathcal C_j$
for the family of available configurations in interval $j$. Construct it
as follows for each positive-weight tree $F$:
\begin{itemize}[nosep]
\item If $B_j>0$ and the expanded order is nonempty, include one
\emph{block configuration} for each block produced by the greedy rule.
A block is a contiguous range of positions, not necessarily a chain
without empty travel.
\item If $B_j=0$ and the expanded order is nonempty, include one
\emph{complete-order configuration} for its entire order, without splitting. Lemma~\ref{lem:trees}
ensures that its excess is zero.
\item An empty order, in either case, yields one direct configuration,
which serves no request and takes exactly $t_j^{\mathrm{base}}$ time.
\end{itemize}
Every tree-derived configuration receives the \emph{raw weight}
$\mu_C=\lambda_F$ of its originating tree. Keep configurations indexed
by their tree and block, even if their orders coincide. Since a tree may
produce several configurations, the sum of raw weights can exceed one.
Finally, add one distinguished direct configuration of raw weight zero
to $\mathcal C_j$, so that empty travel is always available.

\subsection{Combining interval choices into a complete schedule}

For each tuple $(C_1,\ldots,C_J)\in\mathcal C_1\times\cdots\times\mathcal C_J$,
check whether $\sum_j\xi_{C_j}\le T_{\mathrm{rem}}$. This is equivalent
to $T_{\mathrm{base}}+\sum_j\xi_{C_j}\le T$. For every accepted tuple,
execute the forced requests and the chosen configurations in skeleton
order. If a nonforced request occurs more than once, serve its first
occurrence and replace every subsequent service by shortest empty travel
between its pickup and delivery locations. This does not increase the
duration, by \eqref{eq:model-bound}. The resulting revenue is
$W_H+w(\bigcup_j C_j)$, where the union is a set of request identities.
Keep the best route over all tuples and branches. Raw weights are used
only in the approximation proof, not to score tuples.

\subsection{Deterministic algorithm}
\Needspace{25\baselineskip}
\begin{breakablealgorithm}
\captionof{algorithm}{CONFIGURATION}\label{alg:configuration}
\small
\noindent\textbf{Input:} Shortest-path times $d_{ij}$ and request service times $\sigma_\alpha$, requests $S$, origin $o$, budget $T$, fixed rational $0<\theta\le1/20$.\par
\noindent\textbf{Output:} A feasible service sequence $\mathrm{ALG}$ and its revenue.\par\smallskip
\AlgorithmLine{1}{0}{If $S=\varnothing$, return the empty route and revenue zero. Set the accuracy parameters as in \eqref{eq:accuracy_parameters} and initialize $\mathrm{ALG}$ to the empty route.}{}
\AlgorithmLine{2}{0}{\textbf{For} each continuous skeleton starting at $o$ with $|H|\le\lceil1/\eta\rceil-1$ and $J\le\lfloor1/\eta\rfloor+1$:}{}
\AlgorithmLine{3}{1}{Compute $T_{\mathrm{base}}$ and $T_{\mathrm{rem}}$. If $T_{\mathrm{rem}}<0$, proceed to the next skeleton.}{}
\AlgorithmLine{4}{1}{If $J>0$, proceed to Step 5. The forced route (empty when $H=\varnothing$) is feasible by Steps 2 and 3: it is continuous and takes at most $T$ time. Compute its revenue $W_H=\sum_{\alpha\in H}w_\alpha$. Replace $\mathrm{ALG}$ by the forced route if $W_H>w(\mathrm{ALG})$. Proceed to the next skeleton.}{}
\AlgorithmLine{5}{1}{Enumerate the budget vectors in \eqref{eq:conf_grid}. If $T_{\mathrm{rem}}=0$, use only the zero vector.}{}
\AlgorithmLine{6}{1}{\textbf{For} each enumerated budget vector:}{}
\AlgorithmLine{7}{2}{Build the interval auxiliary graphs and solve the joint preflow LP.}{}
\AlgorithmLine{8}{2}{For each interval $j$, pack rooted trees, discard zero-weight trees, and apply the tree-family reduction in Section~\ref{sec:treechoices}. Expand each remaining tree. If $B_j>0$, split each nonempty order by the greedy $q$-rule. If $B_j=0$, retain the entire order. An empty order yields one direct configuration. Give each resulting configuration its originating tree's weight.}{}
\AlgorithmLine{9}{2}{Add a distinguished direct configuration of raw weight zero to each $\mathcal C_j$.}{}
\AlgorithmLine{10}{2}{\textbf{For} each $(C_1,\ldots,C_J)\in\mathcal C_1\times\cdots\times\mathcal C_J$:}{}
\AlgorithmLine{11}{3}{If $\sum_j\xi_{C_j}>T_{\mathrm{rem}}$, proceed to the next tuple. Concatenate the selected configurations with the forced legs in skeleton order.}{}
\AlgorithmLine{12}{3}{Replace repeated services by shortest empty travel as described above. Replace $\mathrm{ALG}$ by the resulting route if its revenue is greater.}{}
\AlgorithmLine{13}{2}{\textbf{End for}.}{}
\AlgorithmLine{14}{1}{\textbf{End for}.}{}
\AlgorithmLine{15}{0}{\textbf{End for}.}{}
\AlgorithmLine{16}{0}{\textbf{Return} $\mathrm{ALG}$ and its revenue.}{}
\end{breakablealgorithm}

For a worked instance of the configuration construction, see
\ref{app:configuration-example}.

\subsection{Running time and approximation analysis}

\ClaimSpace
\begin{papertheorem}\label{thm:runtime}

For every fixed rational $0<\theta\le1/20$, CONFIGURATION is deterministic and has running time
\[
f(1/\theta)\mathcal L^{O(\theta^{-4}\log(1/\theta))},
\]
where $\mathcal L$ is the binary input length and $f$ depends only on $\theta$. With the stated choice of $\theta$, the bound is $f_\varepsilon\mathcal L^{O(\varepsilon^{-4}\log(1/\varepsilon))}$, where $f_\varepsilon$ depends only on $\varepsilon$.

\end{papertheorem}

\begin{proof}

If the input gives direct-edge times rather than shortest-path times,
first compute all-pairs shortest paths (and corresponding empty routes)
in polynomial time. With nonnegative rational edge lengths, a shortest
path can be chosen simple, so each distance is a sum of at most $|V|-1$
input edge lengths and has polynomial encoding length. The constants
$K$ and $L$ can be computed by integer comparisons, so no real logarithm
needs to be evaluated exactly. Put
\[
 H_{\max}=\lceil1/\eta\rceil-1,
 \qquad Q_{\max}=\lfloor1/\eta\rfloor+1.
\]
Thus $h=|H|\le H_{\max}$ and $J\le Q_{\max}$ in any branch. Since
\[
\eta^{-1}=64(K+1)L\theta^{-3}
 =O\bigl(\theta^{-4}\log(1/\theta)\bigr),
\]
we have $H_{\max}+Q_{\max}=O(\theta^{-4}\log(1/\theta))$.

We first count the combinatorial choices. At most $n_{\mathrm{req}}+1$ choices (including a
dummy choice for overcounting) are needed for each of $H_{\max}$ forced
request identities, at most $2n_{\mathrm{req}}+1$ locations are eligible for each
of the $2Q_{\max}$ interval endpoints, and the forced legs and intervals
have at most $2^{H_{\max}+Q_{\max}}$ interleavings. Summing over their possible
numbers gives at most
\[
 N_{\mathrm{skel}}
 \le (H_{\max}+1)(Q_{\max}+1)2^{H_{\max}+Q_{\max}}(n_{\mathrm{req}}+1)^{H_{\max}}(2n_{\mathrm{req}}+1)^{2Q_{\max}}
\]
skeleton candidates. If $T_{\mathrm{rem}}>0$, every grid
coordinate has at most $1+\lfloor2J/\theta\rfloor$ values because
$2\delta T_{\mathrm{rem}}/g=2J/\theta$; hence there are at most
\[
 N_{\mathrm{grid}}\le(1+2Q_{\max}/\theta)^{Q_{\max}}
\]
budget vectors. The zero-slack case has only one vector.

For a single interval the auxiliary graph has at most $n_{\mathrm{req}}+2$ nodes
and $(n_{\mathrm{req}}+2)^2$ arcs. Step 8 applies the explicit reduction in
Section~\ref{sec:treechoices}, leaving at most $q_0=n_{\mathrm{req}}^2+n_{\mathrm{req}}+1$ trees with
positive weight. The reduction preserves the total weight of trees
containing each arc or node and retains the terminal in every tree.
To see that its arithmetic is polynomial, let $p$ be the original
number of positively weighted trees. At each elimination we may find
a dependence using at most $m_j+1$ arc-incidence vectors: choose a maximal
independent set and one dependent vector. Solving the resulting system
by exact elimination and clearing denominators gives integer coefficients
whose absolute values are bounded by $m_j!$ (by the determinant
expansion for a nonsingular $0$--$1$ submatrix and its column replacements).
The original tree weights have polynomial total encoding length by the
constructive theorem; take a common denominator equal to the product
of their denominators. In a reduction step, if $i$ attains the defining
minimum for $t$, the old common denominator need only be multiplied by
$\gamma_i>0$. All new weights are between zero and one. Therefore, after
at most $p$ eliminations, their numerator and denominator bit lengths
are increased by at most $O(p(m_j+1)\log(m_j+2))$. Finding dependences,
comparing ratios, and updating weights consequently take polynomial
bit time. Fixed orderings make all choices deterministic.

Step 1 handles $n_{\mathrm{req}}=0$, so assume $n_{\mathrm{req}}\ge1$. A tree with $k$ request nodes
produces at most $\max\{1,k\}\le n_{\mathrm{req}}$ configurations, including the case
$k=0$ (one direct configuration). Adding the single distinguished direct
configuration gives the explicit family-size bound
\[
 |\mathcal C_j|\le n_{\mathrm{req}}q_0+1\le(n_{\mathrm{req}}+2)^3,
 \qquad
 N_{\mathrm{tuples}}
 \le(n_{\mathrm{req}}+2)^{3Q_{\max}}.
\]
The same bound covers $B_j=0$, when full orders are used without splitting.

It remains to account for the \emph{polynomial-time subroutines}.
Each interval has at most $n_{\mathrm{req}}+1$ flow targets and at most $(n_{\mathrm{req}}+2)^2$
arcs, so the number of flow variables and arc-capacity constraints is
at most $(n_{\mathrm{req}}+1)(n_{\mathrm{req}}+2)^2$ per interval; the remaining variables and
constraints require $O((n_{\mathrm{req}}+2)^2)$ per interval and at most $n_{\mathrm{req}}$ global
constraints. Thus the joint flow LP has $O(J(n_{\mathrm{req}}+2)^3)$ variables and
constraints, with rational coefficients of polynomial bit length for fixed $\theta$.
Standard rational LP algorithms and the constructive packing theorem
are polynomial-time procedures; fixing implementations of these
procedures gives an absolute exponent $c_0$ such that all LP solves,
packings, support reductions, and candidate feasibility/revenue
checks for a fixed branch and tuple take at most
$f_0(1/\theta)(\mathcal L+2)^{c_0}$ bit operations. Multiplying these bounds yields
\[
 \begin{aligned}
 \text{time}\ &\le f_0(1/\theta)(\mathcal L+2)^{c_0}
   N_{\mathrm{skel}}N_{\mathrm{grid}}N_{\mathrm{tuples}}\\
 &\le f(1/\theta)(\mathcal L+2)^{H_{\max}+5Q_{\max}+c_0},
 \end{aligned}
\]
where all factors independent of the input length are absorbed into
$f$. This proves the claimed
$f(1/\theta)\mathcal L^{O(\theta^{-4}\log(1/\theta))}$
bound.
 Finally, $\theta=\Theta(\varepsilon)$ gives the
accuracy-dependent bound.

\end{proof}

\paragraph{Preserving a near-optimal branch}
\ClaimSpace
\begin{paperlemma}\label{lem:branch}

If $W^*>0$, an enumerated skeleton and budget vector admit pairwise request-disjoint interval routes, disjoint also from $H$, whose total revenue together with $W_H$ is at least $(1-\theta)W^*$. Each such interval route has duration at most $t_j^{\mathrm{base}}+B_j$.

\end{paperlemma}

\begin{proof}

Take an optimal service route and remove zero-revenue services,
replacing those loaded traversals by empty travel and shortcutting if
necessary. This does not decrease the revenue or increase the duration.
Let $W^*>0$ denote its revenue. Call a remaining request \emph{large}
if $w_\alpha>\eta W^*$ and \emph{light} otherwise. Let $H$
be the large requests in their optimal service order, and put $h=|H|$.
They are the only requests made \emph{forced} in our skeleton. Since
$h\eta W^*<\sum_{\alpha\in H}w_\alpha\le W^*$ whenever
$h>0$, we have $h<1/\eta$ and hence
$h\le\lceil1/\eta\rceil-1$.

The forced services partition the optimal order into $h+1$
\emph{gaps}, including the portions before the first and after the
last forced service. In each gap, take the requests in order and
construct \emph{light groups} greedily: starting from the first
ungrouped request, keep adding successive light requests until their
revenue first reaches at least $\eta W^*$, or until the gap ends.
A group that reaches the threshold is called \emph{completed}; a
remaining final group with revenue below the threshold is
\emph{incomplete}. The word ``completed'' refers only to reaching
the \emph{revenue threshold}, not to fixing the group as part of the
skeleton. Since every light request has revenue at most
$\eta W^*$, a completed group's revenue is in
$[\eta W^*,2\eta W^*)$, and an incomplete group's revenue is
below $\eta W^*$. A gap with no light requests will give an empty
optional interval.

Let $c$ be the total number of completed light groups. Each completed
group and each of the $h$ large requests consists of a set of
requests disjoint from all the others, and each accounts for at least
$\eta W^*$ revenue. Therefore
\[
(h+c)\eta W^*\le W^*,
\qquad h+c\le\lfloor1/\eta\rfloor.
\]
Each gap contributes its completed groups and at most one additional
interval (for an incomplete group or for an empty gap). Hence the number of
optional intervals is at most
\[
J\le c+(h+1)\le\lfloor1/\eta\rfloor+1.
\]
We now convert these \emph{request groups} into consecutive pieces
of the actual vehicle route. Put a boundary between successive light
groups at the preceding group's final delivery location. The empty
drive from that point to the next group's first pickup belongs to
\emph{the following optional interval}. An empty drive leading from
the last group of a gap to the next forced pickup belongs to
\emph{the preceding optional interval}. Thus the final group in a
gap may have both an incoming and an outgoing boundary empty drive;
all such drives count toward that interval's duration but not its
revenue. An empty gap has a direct empty-travel interval. At the end
of the optimal route, stop at the last rewarded delivery (no return
trip is needed). The endpoints are always the origin or request
endpoints.

Only the identities and positions of the forced requests and the
ordered interval endpoints are recorded in the skeleton. The
\emph{light-group membership is not recorded}; the algorithm later
chooses the contents of each optional interval using the LP. This is
why $c$ appears in the bound on $J$ even though completed light
groups are not forced skeleton elements. The counting bounds above
ensure this skeleton is among those enumerated.

Write $L_j$ for the duration of the $j$th optional route piece,
\emph{including both its assigned empty drives and its service legs},
and let $e_j=L_j-t_j^{\mathrm{base}}\ge0$ be its excess.
Since these optional route pieces and the forced service legs
partition the entire trimmed optimal route without missing or
double-counting travel,
\[
L_{\mathrm{OPT}}=\sum_{j=1}^J L_j+
\sum_{\alpha\in H}\sigma_\alpha\le T.
\]
Consequently,
\begin{equation}
\sum_{j=1}^{J}e_j
= L_{\mathrm{OPT}}-T_{\mathrm{base}}
\le T-T_{\mathrm{base}}=T_{\mathrm{rem}}.
\label{eq:conf_opt_excess}
\end{equation}
If $J=0$, the forced route itself is the desired branch, with the empty budget vector. Otherwise, if $T_{\mathrm{rem}}>0$, replace every interval with $e_j>\delta T_{\mathrm{rem}}$ by its direct baseline, keeping all endpoints and $T_{\mathrm{base}}$ fixed. By \eqref{eq:conf_opt_excess}, fewer than $1/\delta$ intervals are replaced. Each has revenue at most $2\eta W^*$, so the lost revenue is at most $(2\eta/\delta)W^*=\theta W^*$. Every retained interval has $e_j\le\delta T_{\mathrm{rem}}$. Assign $B_j=\lceil e_j/g\rceil g$ to a retained interval and $B_j=0$ to a replaced interval. Since $g=\theta\delta T_{\mathrm{rem}}/J\le\delta T_{\mathrm{rem}}$, these values obey $B_j\le2\delta T_{\mathrm{rem}}$. The total rounding increase is at most $Jg=\theta\delta T_{\mathrm{rem}}$, so

\[
\sum_{j=1}^{J}B_j\le T_{\mathrm{rem}}+\theta\delta T_{\mathrm{rem}}=(1+\theta\delta)T_{\mathrm{rem}}.
\]

Hence the vector satisfies \eqref{eq:conf_grid} and is enumerated. If $T_{\mathrm{rem}}=0$, \eqref{eq:conf_opt_excess} gives $e_j=0$ for every interval; omit nothing and use $B_j=0$. The retained routes preserve the distinct request identities of the optimal route, proving the lemma.

\end{proof}

\paragraph{Comparing a route with the joint LP}
\ClaimSpace
\begin{paperlemma}\label{lem:lp}

For the branch in Lemma~\ref{lem:branch}, the joint preflow LP is feasible and its optimal value satisfies

\begin{equation}
W_H+U\ge(1-\theta)W^*.
\label{eq:conf_lp_value}
\end{equation}

\end{paperlemma}

\begin{proof}

Consider a retained route for interval $j$ and denote its duration
(after any replacement by the baseline in Lemma~\ref{lem:branch}) by
$L'_j$. For each request $\alpha$ it serves, retain that service and
replace all preceding and following travel by shortest empty routes.
The triangle inequality for $d$ and the lower bound on service times give
\[
 t_j^{\mathrm{base}}+\Delta_\alpha^j\le L'_j\le t_j^{\mathrm{base}}+B_j.
\] Thus $\alpha\in S_j$. Its service order defines a simple root-to-terminal path in the auxiliary graph, with no greater duration. Give this path arc values one and give its request nodes coverage one; all remaining values are zero. For an empty interval use the direct root-to-terminal arc. These values satisfy the root equation, preflow balances, all coverage cuts, and the interval cost bound. The retained intervals are disjoint in request identities and exclude $H$, by Lemma~\ref{lem:branch}, so the cross-interval constraints also hold. Their revenue is a feasible LP objective; Lemma~\ref{lem:branch} therefore yields \eqref{eq:conf_lp_value}.

\end{proof}

\paragraph{Properties of the tree packing}
To build executable interval choices from the fractional LP solution, we first traverse each packed tree along a root-to-terminal backbone, returning empty from its other branches. The formal terminal forces every tree to end at the prescribed interval destination. The next lemma shows that this traversal spends, on average, at most twice the LP allowance beyond direct travel.

\ClaimSpace
\begin{paperlemma}\label{lem:trees}

For each interval $j$, the optimal preflow admits a family of polynomially many rooted, possibly non-spanning trees $F$ with positive weights $\lambda_F$ summing to one, each containing $v_j^\dagger$. Here $\kappa_\alpha^j:=\sum_{F:\alpha\in V(F)}\lambda_F$ is the total weight of trees containing request $\alpha$. Every request has $\kappa_\alpha^j\ge z_\alpha^j$. Expanding each tree into a route gives a nonnegative excess $h_F$ above the direct empty-trip duration $t_j^{\mathrm{base}}$, satisfying

\begin{equation}
\begin{gathered}
\sum_F\lambda_F=1, \\
\kappa_\alpha^j=\sum_{F:\alpha\in V(F)}\lambda_F\le1, \\
\sum_F\lambda_F h_F\le2B_j.
\end{gathered}
\label{eq:conf_tree_excess}
\end{equation}

\end{paperlemma}

\begin{proof}

Apply \cite[Theorem~3]{ref6} with total packing mass one.
For every nonroot auxiliary node $q$, write
\[
 \Lambda_q^j=\min_{q\in Q\subseteq N_j\setminus\{o_j\}}
                  x^j(\delta_j^-(Q)).
\]
The cut constraints give $\Lambda_\alpha^j\ge z_\alpha^j$
for every admissible request and
$\Lambda_{v_j^\dagger}^j\ge1$ for the terminal.
The packing theorem specifies the total weight of trees containing each
nonroot node exactly:
\[
 \sum_{F:q\in V(F)}\lambda_F=\min\{1,\Lambda_q^j\}.
\]
Therefore, using $0\le z_\alpha^j\le1$,
\[
 z_\alpha^j\le \min\{1,\Lambda_\alpha^j\}
   =\kappa_\alpha^j\le1.
\]
In particular, the total weight of trees containing the terminal is
exactly one; since the
nonnegative tree weights sum to one, every positive-weight tree
contains $v_j^\dagger$. The terminal-coverage constraint does not force other admissible request
nodes to appear in every tree (a fully covered request may nevertheless
be required by its own coverage constraint).

Put $C_F:=\sum_{e\in A(F)}c_e^j$. The unique root-to-terminal
path (the \emph{spine}) of $F$ represents an executable journey from
$u_j$ to $v_j$, including any request services on that path.
Consequently its cost is at least the shortest empty-travel distance
$t_j^{\mathrm{base}}=d_{u_jv_j}$, and the additional tree arcs
have nonnegative cost. Thus $C_F\ge t_j^{\mathrm{base}}$.
For the \emph{average} cost, we have
\[
\begin{aligned}
 \sum_F\lambda_FC_F
 &=\sum_{e\in A_j}c_e^j
       \sum_{F:e\in A(F)}\lambda_F\\
 &\le\sum_{e\in A_j}c_e^jx_e^j\\
 &\le t_j^{\mathrm{base}}+B_j.
\end{aligned}
\]
The equality follows by reversing the order of summation. Since arc costs
are nonnegative, the first inequality follows from $\sum_{F:e\in A(F)}\lambda_F\le x_e^j$, while the second is
precisely the interval-time constraint~\eqref{eq:conf_lp_time}.

It remains to convert each tree into a service walk. Every arc
entering a request node $\beta$ represents one downward service of
$\beta$. On an off-spine arc $\alpha\to\beta$, the downward
movement starts at $f_\alpha$, travels empty to $s_\beta$, then
serves $\beta$, at cost
$c^j_{\alpha\beta}=d_{f_\alpha s_\beta}+\sigma_\beta$.
After exploring the branch below $\beta$, the server can return
\emph{empty} from $f_\beta$ to $f_\alpha$, because
\[
 d_{f_\beta f_\alpha}
 \le d_{f_\beta s_\beta}+d_{s_\beta f_\alpha}
 \le\sigma_\beta+d_{f_\alpha s_\beta}
 =c^j_{\alpha\beta}.
\]
Here symmetry of $d$, its triangle inequality, and the service-time
lower bound $\sigma_\beta\ge d_{s_\beta f_\beta}$ are all used.
For a root-to-request arc $o_j\to\beta$ the analogous return to
$u_j$ costs at most $d_{u_js_\beta}+\sigma_\beta$.
A terminal arc cannot be off-spine, since the terminal has no
outgoing arcs and there is only one root-to-terminal path. Explore
each off-spine subtree and return before proceeding along the spine.
This serves each request node exactly once and terminates at $v_j$.

Write $C_{\mathrm{sp}}$ for the spine arc cost and
$C_{\mathrm{off}}=C_F-C_{\mathrm{sp}}$ for the sum of the other
arc costs. The traversal costs at most
$C_{\mathrm{sp}}+2C_{\mathrm{off}}
=2C_F-C_{\mathrm{sp}}\le2C_F-t_j^{\mathrm{base}}$.
Replacing the empty travel before, between, and after the services by
shortest empty paths can only shorten the walk. Let $H_F$ be the
resulting duration
and put $h_F=H_F-t_j^{\mathrm{base}}$. Then the triangle
inequality gives $h_F\ge0$, and
\[
 h_F\le2(C_F-t_j^{\mathrm{base}}).
\]
Finally, by the cost inequalities already proved and
$\sum_F\lambda_F=1$,
\[
 \sum_F\lambda_F h_F
 \le 2\left(\sum_F\lambda_F C_F-t_j^{\mathrm{base}}\right)
 \le2B_j.
\]
\end{proof}

\paragraph{Cost and coverage after splitting}
Although the tree routes have small average excess, an individual tree route may be too long to place in one interval. We partition its request order into shorter blocks. The next lemma bounds each block's excess, the total weight of the resulting blocks, and the extra excess created by cutting the original route. The bounds control both coverage and the excess used in rounding.

\ClaimSpace
\begin{paperlemma}\label{lem:configurations}

For an interval with budget $B_j>0$, the construction yields configurations $C$. Each is an ordered block of distinct requests (possibly empty), served from $u_j$ to $v_j$; $\xi_C$ is its duration minus the empty-trip duration $t_j^{\mathrm{base}}$. A tree-derived configuration has \emph{raw weight} $\mu_C=\lambda_F$, the weight of its originating tree; the distinguished direct configuration has raw weight zero. One tree may produce several blocks, so the raw weights need not sum to one; they will be multiplied by the probability scaling factor $\chi$ from \eqref{eq:accuracy_parameters} to obtain selection probabilities. These quantities satisfy

\begin{equation}
\begin{aligned}0\le\xi_C&\le(K+1)B_j,\\ \sum_C\mu_C&\le1+\frac2K,\\ \sum_C\mu_C\xi_C&\le2\left(1+\frac1K\right)B_j,\\ \sum_{C:\alpha\in C}\mu_C&=\kappa_\alpha^j\in[z_\alpha^j,1].\end{aligned}
\label{eq:conf_config_bounds}
\end{equation}

For $B_j=0$, each positive-weight tree yields exactly one configuration,
namely its entire expanded request order (which may be empty). Its
excess is zero and its raw weight is $\lambda_F$. There may be several
such trees for the same interval. The raw weights sum to one, and for
each request $\alpha$ the sum of the raw weights of configurations
containing it is $\kappa_\alpha^j$.

\end{paperlemma}

\begin{proof}

Fix an interval with $B_j>0$ and abbreviate its endpoints, baseline
duration, and budget by $u,v,t_0,B$, respectively. Consider a nonempty
expanded order $P=(\alpha_1,\ldots,\alpha_t)$ obtained from a tree $F$.
For each request $\alpha$ in $P$, let $\tau_\alpha$ be its completion
time measured from the start of the interval, and put
\[
\begin{aligned}
 A_\alpha&=d_{us_\alpha}+\sigma_\alpha,\\
 \Delta_\alpha&=A_\alpha+d_{f_\alpha v}-t_0,\\
 q_\alpha&=\tau_\alpha-A_\alpha.
\end{aligned}
\]
Here $A_\alpha$ is the time needed to complete $\alpha$ if it is served
first, $\Delta_\alpha$ is the excess of serving it alone and ending at
$v$, and $q_\alpha$ is its delay in $P$. Thus $0\le\Delta_\alpha\le B$
by admissibility, and $q_{\alpha_1}=0$. For consecutive requests
$\alpha,\beta$, the duration between their completions is
$d_{f_\alpha s_\beta}+\sigma_\beta$. Consequently,
\[
 q_\beta-q_\alpha=A_\alpha+d_{f_\alpha s_\beta}+\sigma_\beta-A_\beta\ge0.
\]
The inequality follows from $\sigma_\alpha\ge d_{s_\alpha f_\alpha}$
and the triangle inequality. Thus the $q$ values are nondecreasing.
Let $h$ be the excess of the entire order $P$. By the definitions,
\[
 h=\tau_{\alpha_t}+d_{f_{\alpha_t}v}-t_0
   =q_{\alpha_t}+\Delta_{\alpha_t}\ge q_{\alpha_t}.
\]

\emph{Excess of one block.} The independently served block
$C=(\alpha_r,\ldots,\alpha_s)$ has duration
$A_{\alpha_r}+(\tau_{\alpha_s}-\tau_{\alpha_r})+d_{f_{\alpha_s}v}$.
Subtract the baseline and use $\tau_\alpha=A_\alpha+q_\alpha$:
\[
 \xi_C=q_{\alpha_s}-q_{\alpha_r}+\Delta_{\alpha_s}
 \le (K+1)B.
\]
The final inequality uses the greedy threshold $KB$ and individual
admissibility. Nonnegativity follows from the triangle inequality.

\emph{Number of blocks.} Suppose the greedy splitting procedure yields
$b$ blocks, with first indices $r_1=1<r_2<\cdots<r_b$ and last indices
$s_1,\ldots,s_b$. By maximality of each nonfinal block,
$q_{\alpha_{r_{i+1}}}-q_{\alpha_{r_i}}>KB$ for $1\le i<b$;
otherwise its successor's first request could have been added to it.
For $b\ge2$, summing these inequalities gives
\[
 (b-1)KB<q_{\alpha_{r_b}}-q_{\alpha_1}
 =q_{\alpha_{r_b}}\le q_{\alpha_t}\le h.
\]
For $b=1$, the desired inequality follows from $h\ge0$. Hence
\begin{equation}
(b-1)KB\le h.
\label{eq:conf_cut_count}
\end{equation}

\emph{Sum of block excesses.} Write $C_i=(\alpha_{r_i},\ldots,\alpha_{s_i})$.
Since the blocks partition $P$ and the $q$ values are nondecreasing,
\[
 \sum_{i=1}^b(q_{\alpha_{s_i}}-q_{\alpha_{r_i}})
 \le q_{\alpha_t}-q_{\alpha_1}=q_{\alpha_t}.
\]
Indeed, the left-hand sum omits only the nonnegative increases across
block boundaries. Since $s_b=t$ and all $\Delta$ values are at most $B$,
\[
 \sum_{i=1}^b\Delta_{\alpha_{s_i}}
 \le\Delta_{\alpha_t}+(b-1)B.
\]
Adding these bounds and using $h=q_{\alpha_t}+\Delta_{\alpha_t}$
and \eqref{eq:conf_cut_count}, we obtain
\begin{equation}
\begin{aligned}
 \sum_{i=1}^b\xi_{C_i}&\le h+(b-1)B\\
 &\le\left(1+\frac1K\right)h.
\end{aligned}
\label{eq:conf_block_total}
\end{equation}

Give each configuration derived from tree $F$ raw weight $\lambda_F$.
Write $b_F$ for the number of its configurations. By
\eqref{eq:conf_cut_count}, $b_F\le1+h_F/(KB)$; this also holds for
an empty tree order, which yields one direct zero-excess configuration.
The distinguished direct configuration has raw weight zero. Consequently,
using \eqref{eq:conf_tree_excess},
\[
\sum_C\mu_C=\sum_F\lambda_F b_F
 \le\sum_F\lambda_F\left(1+\frac{h_F}{KB}\right)
 \le1+\frac{2}{K}.
\]
Likewise \eqref{eq:conf_block_total} gives
\[
\sum_C\mu_C\xi_C
=\sum_F\lambda_F\sum_{C\text{ from }F}\xi_C
\le\left(1+\frac1K\right)\sum_F\lambda_F h_F
\le2\left(1+\frac1K\right)B.
\]
For a request $\alpha$, a tree containing it contributes exactly one
configuration containing it, because the blocks partition that tree's
request order. A tree not containing it contributes none. Hence
\[
\sum_{C:\alpha\in C}\mu_C=\sum_{F:\alpha\in V(F)}\lambda_F
=\kappa_\alpha^j,
\]
which lies between $z_\alpha^j$ and one by Lemma~\ref{lem:trees}.
It remains to consider an interval with $B_j=0$. Lemma~\ref{lem:trees} gives $\sum_F\lambda_Fh_F=0$. Since every $h_F\ge0$, every positive-weight expanded route has excess zero. Use the full order of each tree as one configuration, with its own weight $\lambda_F$, without splitting or dividing by $B$. Their weights sum to one (the additional direct option has raw weight
zero), and the total raw weight of configurations containing $\alpha$
remains $\kappa_\alpha^j$.

\end{proof}

\paragraph{From configuration families to a feasible tuple}
To prove that a good feasible tuple exists among the enumerated choices, we analyze a hypothetical independent selection of one configuration per interval. This random experiment does not belong to the implemented algorithm, but its expected revenue provides a lower bound on the best tuple the algorithm eventually finds. In interval $j$, choose each tree-derived configuration $C$ with
probability $\chi\mu_C$, and choose the distinguished direct configuration
with the remaining probability $1-\chi\sum_C\mu_C$. The sum includes all
tree-derived configurations, even empty ones; the distinguished direct
configuration itself has raw weight zero. By \eqref{eq:accuracy_parameters}, $1/K\le\theta$, $\chi\le1/2$, and $0<\theta\le1/20$. Hence Lemma~\ref{lem:configurations} gives

\[
\chi\sum_C\mu_C\le \chi\left(1+\frac2K\right)
\le\frac{1+2\theta}{2}<1.
\]

For each interval $j$, define a random variable $X_j$ by $X_j=\xi_C$ when configuration $C$ is selected. In particular, $X_j=0$ for the distinguished direct configuration. When $\sum_jX_j>T_{\mathrm{rem}}$, call the outcome an \emph{overflow} and use the all-baseline route, which still serves the forced requests $H$. Otherwise, use the selected tuple and remove repeated service as described in the algorithm. The revenue proof will condition on whether a particular request is selected in one interval. Thus an unconditional overflow bound would not suffice: we need the probability of exceeding the deadline to remain small even after that interval's selection is fixed.

\ClaimSpace
\begin{paperlemma}\label{lem:overflow}

If $T_{\mathrm{rem}}>0$, the overflow probability is at most $\theta$, even conditional on fixing any one interval's choice of a configuration with positive selection probability. If $T_{\mathrm{rem}}=0$, overflow never occurs.

\end{paperlemma}

\begin{proof}

Put $c=2(K+1)\delta=\theta^2/(16L)$. By the grid bounds \eqref{eq:conf_grid} and Lemma~\ref{lem:configurations}, specifically \eqref{eq:conf_config_bounds},

\begin{equation}
\begin{gathered}
0\le X_j\le(K+1)B_j\le cT_{\mathrm{rem}},\\
\sum_j\mathbb E X_j
\le2\chi\left(1+\frac1K\right)\sum_jB_j
\le(1-\theta)T_{\mathrm{rem}}.
\end{gathered}
\label{eq:conf_selection_moments}
\end{equation}

The expectation bound follows by multiplying each excess by its
selection probability: $\mathbb E X_j=\chi\sum_C\mu_C\xi_C$.
Summing the bound in Lemma~\ref{lem:configurations}, applying the grid
bound on $\sum_j B_j$, and substituting \eqref{eq:accuracy_parameters}
gives the last inequality of \eqref{eq:conf_selection_moments}.

If $T_{\mathrm{rem}}=0$, then all $B_j$ and $X_j$ are zero; if $J=0$,
there is no excess. In either case overflow is impossible.
Hence assume $T_{\mathrm{rem}}>0$ and $J>0$. Fix the choice of a
configuration of positive selection probability in interval $j$.
Until the conditional bound is established, probabilities and expectations
are taken under this condition. For each $i\ne j$, put $Z_i=X_i/T_{\mathrm{rem}}$. Because interval
selections are mutually independent, these variables retain their original
distributions and remain mutually independent. Let $Y=\sum_{i\ne j}Z_i$.
By \eqref{eq:conf_selection_moments}, $0\le Z_i\le c$ and
$\mathbb E Y\le1-\theta$. Because the fixed interval contributes at most
$cT_{\mathrm{rem}}$, overflow implies $Y>1-c$.

Let $\lambda\in(0,1]$ be a parameter to be chosen below. Convexity of the exponential gives the chord
bound $e^{\lambda x/c}\le1+(e^\lambda-1)x/c$ for $0\le x\le c$.
Taking expectations and using $1+x\le e^x$ gives
\[
 \mathbb E e^{\lambda Z_i/c}
 \le\exp\!\left((e^\lambda-1)\mathbb E Z_i/c\right).
\]
Multiply over the independent intervals to obtain
\begin{equation}
 \mathbb E e^{\lambda Y/c}
 \le\exp\!\left((e^\lambda-1)(1-\theta)/c\right).
\label{eq:conf_exponential}
\end{equation}
For $0<\lambda\le1$, the Taylor series gives
$e^\lambda-1\le\lambda+\lambda^2$, since
$\sum_{k\ge2}1/k!=e-2<1$. As the exponential is increasing,
Markov's inequality applied to the nonnegative variable $e^{\lambda Y/c}$ gives
\[
\begin{aligned}
 \Pr(Y>1-c)&=\Pr(e^{\lambda Y/c}>e^{\lambda(1-c)/c})\\
 &\le e^{-\lambda(1-c)/c}\,\mathbb E e^{\lambda Y/c}.
\end{aligned}
\]
Since $L\ge1$ and $\theta\le1/20$, we have
$c=\theta^2/(16L)\le\theta/2$. Combining the preceding inequality
with \eqref{eq:conf_exponential} yields
\begin{equation}
\begin{aligned}
\Pr(\mathrm{overflow}\mid\text{fixed interval choice})
 &\le \Pr(Y>1-c)\\
 &\le\exp\!\left(\frac{(\lambda+\lambda^2)(1-\theta)-\lambda(1-c)}{c}\right)\\
 &\le\exp\!\left(\frac{-\lambda\theta/2+\lambda^2}{c}\right).
\end{aligned}
\label{eq:conf_conditional_overflow}
\end{equation}
The last step uses $\lambda(c-\theta)\le-\lambda\theta/2$
and $(1-\theta)\lambda^2\le\lambda^2$.
Choose $\lambda=\theta/4$ to minimize the quadratic numerator:
$-\lambda\theta/2+\lambda^2=-\theta^2/16$. Thus the conditional
probability is at most
\[
 \exp(-\theta^2/(16c))=e^{-L}\le\theta,
\]
by the definition of $c$ and $L\ge\log_2(1/\theta)\ge\ln(1/\theta)$.

For the unconditional bound, let $\mathcal O$ be the overflow event
and fix any interval $j$. Write $\mathcal E_C$ for the event of selecting
configuration $C$ in that interval. Summing over all configurations of positive selection
probability, including the distinguished direct one, the law of total
probability gives
\[
 \Pr(\mathcal O)=\sum_C\Pr(\mathcal E_C)\Pr(\mathcal O\mid\mathcal E_C)
 \le\theta\sum_C\Pr(\mathcal E_C)=\theta.
\]
\end{proof}

\paragraph{Controlling duplicate revenue across intervals}
A request may occur in several selected configurations, but earns its
revenue only once. Also, the total weight of the trees containing a
request can be larger than its LP coverage. The next proof handles
both issues by assigning a number in $[0,1]$ to each request in each
interval, and combining these numbers without counting the request twice.

\ClaimSpace
\begin{paperlemma}\label{lem:revenue}

For any enumerated branch, the random experiment with baseline fallback has expected revenue at least $W_H+\rho_{\mathrm{cov}} U$, where $\rho_{\mathrm{cov}}=1-e^{-\chi}-\chi\theta$. Consequently, some feasible tuple enumerated by CONFIGURATION has at least this revenue.

\end{paperlemma}

\begin{proof}

If $J=0$, the LP objective is the empty sum $U=0$. The empty tuple
corresponds to the feasible forced route, evaluated in Step 4, and proves
both conclusions.
Assume $J>0$. Fix a nonforced request $\alpha$. For an interval in which it is not
admissible, set $z_\alpha^j=\kappa_\alpha^j=0$. Let $I_{\alpha j}$ be
one if the selected configuration in interval $j$ contains $\alpha$,
and zero otherwise. By Lemma~\ref{lem:configurations},
$\Pr(I_{\alpha j}=1)=\chi\kappa_\alpha^j$.
Define
\[
 Y_{\alpha j}=\begin{cases}
 (z_\alpha^j/\kappa_\alpha^j)I_{\alpha j},&\kappa_\alpha^j>0,\\
 0,&\kappa_\alpha^j=0.
 \end{cases}
\]
The ratio $z_\alpha^j/\kappa_\alpha^j$ gives a bookkeeping credit, not an additional random choice or a rule for removing requests. Tree packing may cover $\alpha$ with total weight $\kappa_\alpha^j>z_\alpha^j$; the credit aligns both the revenue estimate and the overflow-loss bound with the LP coverage $z_\alpha^j$. Since $0\le z_\alpha^j\le\kappa_\alpha^j$, the variable satisfies
$0\le Y_{\alpha j}\le1$ and $\mathbb E Y_{\alpha j}=\chi z_\alpha^j$.
Put $z_\alpha^{\mathrm{tot}}=\sum_jz_\alpha^j\le1$ and define
\[
 Y_\alpha=1-\prod_{j=1}^J(1-Y_{\alpha j}).
\]
Then $0\le Y_\alpha\le1$, and it is zero if the request occurs in none
of the selected configurations. It also satisfies
$Y_\alpha\le\sum_jY_{\alpha j}$, since for any $y_j\in[0,1]$,
\[
\begin{aligned}
1-\prod_{j=1}^J(1-y_j)
 &=\sum_{i=1}^J\left(\prod_{j=1}^{i-1}(1-y_j)-\prod_{j=1}^i(1-y_j)\right)\\
 &=\sum_{i=1}^J y_i\prod_{j=1}^{i-1}(1-y_j)\le\sum_{i=1}^J y_i,
\end{aligned}
\]
where an empty product is one. Apply this inequality pointwise to
$y_j=Y_{\alpha j}$.

\emph{Expected coverage before the time test.} The variables
$Y_{\alpha j}$ are independent across intervals, so the expectation of
their product of complements is the product of the expectations.
Using $1-x\le e^{-x}$ and the concavity of $1-e^{-\chi x}$ on $[0,1]$,
we obtain
\begin{equation}
\begin{aligned}
 \mathbb E Y_\alpha
 &=1-\prod_j(1-\chi z_\alpha^j)\\
 &\ge1-e^{-\chi z_\alpha^{\mathrm{tot}}}\\
 &\ge(1-e^{-\chi})z_\alpha^{\mathrm{tot}}.
\end{aligned}
\label{eq:conf_coverage_union}
\end{equation}
The last inequality is the chord bound between $0$ and $1$ for this
concave function.

\emph{Loss due to the time test.} Let $\mathcal O$ denote overflow and $\mathbf1_{\mathcal O}$ its
indicator. For a fixed interval $j$, let $\mathcal E_C$ be the event
that configuration $C$ is selected, and let $y_C$ be the value of
$Y_{\alpha j}$ on this event. Lemma~\ref{lem:overflow} bounds the
conditional probability of $\mathcal O$ by $\theta$, even though the
overflow event and $Y_{\alpha j}$ need not be independent. Since $y_C\ge0$,
\[
 \mathbb E[Y_{\alpha j}\mathbf1_{\mathcal O}\mid\mathcal E_C]
 =y_C\Pr(\mathcal O\mid\mathcal E_C)\le\theta y_C.
\]
By the law of total expectation, summing over configurations with
positive selection probability (including the distinguished direct one),
\[
\begin{aligned}
 \mathbb E[Y_{\alpha j}\mathbf1_{\mathcal O}]
 &=\sum_C\Pr(\mathcal E_C)
     \mathbb E[Y_{\alpha j}\mathbf1_{\mathcal O}\mid\mathcal E_C]\\
 &\le\theta\sum_C\Pr(\mathcal E_C)y_C
 =\theta\mathbb E Y_{\alpha j}=\theta\chi z_\alpha^j.
\end{aligned}
\]
Using $Y_\alpha\le\sum_jY_{\alpha j}$ yields
\begin{equation}
 \mathbb E[Y_\alpha\mathbf1_{\mathcal O}]
 \le\theta\chi z_\alpha^{\mathrm{tot}}.
\label{eq:conf_coverage_loss}
\end{equation}

On a nonoverflow outcome, the server earns $w_\alpha$ whenever
at least one selected configuration contains $\alpha$, even after
removing repeated services. Hence $w_\alpha Y_\alpha$ is a lower
bound on its revenue from $\alpha$. On overflow, the baseline route
still earns $W_H$. Write $\overline{\mathcal O}$ for the nonoverflow
event. Since $\mathbf1_{\overline{\mathcal O}}=1-\mathbf1_{\mathcal O}$,
\[
\begin{aligned}
 \mathbb E[Y_\alpha\mathbf1_{\overline{\mathcal O}}]
 &=\mathbb E Y_\alpha-\mathbb E[Y_\alpha\mathbf1_{\mathcal O}]\\
 &\ge(1-e^{-\chi})z_\alpha^{\mathrm{tot}}-\theta\chi z_\alpha^{\mathrm{tot}}\\
 &=\rho_{\mathrm{cov}} z_\alpha^{\mathrm{tot}},
\end{aligned}
\]
where the inequality uses \eqref{eq:conf_coverage_union} and
\eqref{eq:conf_coverage_loss}. If $W_{\mathrm{rand}}$ is the revenue
of the hypothetical experiment including the baseline fallback, then
\[
 W_{\mathrm{rand}}\ge W_H+\sum_{\alpha\notin H}
   w_\alpha Y_\alpha\mathbf1_{\overline{\mathcal O}}.
\]
Taking expectations and using nonnegative revenues gives
\[
 \mathbb E W_{\mathrm{rand}}\ge W_H+\rho_{\mathrm{cov}}
 \sum_{\alpha\notin H}w_\alpha z_\alpha^{\mathrm{tot}}
 =W_H+\rho_{\mathrm{cov}}U.
\]
CONFIGURATION enumerates every feasible tuple, including the all-baseline
fallback, so the best revenue in the branch is at least this expectation.

\end{proof}

\paragraph{Final approximation bound}
\ClaimSpace
\begin{papertheorem}\label{thm:ratio}

For every fixed $0<\varepsilon<1-e^{-1/2}$, CONFIGURATION, with the stated rational choice of $\theta$, is a deterministic polynomial-time $(1-e^{-1/2}-\varepsilon)$-approximation algorithm for the weighted Dial-a-Ride problem under the symmetric model of Section~\ref{sec:model}, in either detour convention. More generally, for every fixed rational $0<\theta\le1/20$, its returned revenue satisfies

\begin{equation}
W\ge\left(1-e^{-1/2}-\frac32\theta\right)W^*.
\label{eq:conf_main_ratio}
\end{equation}

\end{papertheorem}

\begin{proof}

Every tuple accepted by the time test has duration at most $T_{\mathrm{base}}+T_{\mathrm{rem}}=T$; removing repeated services preserves feasibility and request identities. If $W^*=0$, the guarantee is immediate. Otherwise, use the branch of Lemma~\ref{lem:branch}. If it has no optional intervals, its forced route attains at least $(1-\theta)W^*$, which is stronger than the asserted bound. In all other cases, Lemma~\ref{lem:lp} gives \eqref{eq:conf_lp_value}, and Lemma~\ref{lem:revenue} guarantees an enumerated feasible tuple with revenue at least $W_H+\rho_{\mathrm{cov}}U$.

We first estimate $\chi$. Because $1/K\le\theta$ and $\delta\le\theta$,
\[
 1-2\theta\le\frac{1-\theta}{(1+\theta)(1+\theta^2)}
 \le 2\chi\le1.
\]
For the first inequality, multiplying by the positive denominator
leaves $\theta^2+\theta^3+2\theta^4\ge0$. Thus
$1/2-\theta\le\chi\le1/2$, so
\[
 \rho_{\mathrm{cov}}=1-e^{-\chi}-\theta\chi
 \ge1-e^{-1/2+\theta}-\theta/2>0.
\]
Indeed $e^{-1/2+\theta}\le e^{-9/20}\le20/29$ and
$\theta/2\le1/40$. Also $\rho_{\mathrm{cov}}\le1$. Using
\eqref{eq:conf_lp_value},
\[
\begin{aligned}
W&\ge W_H+\rho_{\mathrm{cov}} U\ge\rho_{\mathrm{cov}}(W_H+U)\\
 &\ge(1-\theta)\rho_{\mathrm{cov}} W^*\\
 &\ge\bigl[1-\theta-(1-\theta)e^{-1/2+\theta}-\theta/2\bigr]W^*\\
 &\ge\left(1-e^{-1/2}-\tfrac32\theta\right)W^*.
\end{aligned}
\]
The last inequality uses $(1-\theta)e^\theta\le1$, which follows from
$1-\theta\le e^{-\theta}$. The displayed bound is
\eqref{eq:conf_main_ratio}. Since $3\theta/2\le\varepsilon$, it implies
$W\ge(1-e^{-1/2}-\varepsilon)W^*$.

The running-time bound follows from Theorem~\ref{thm:runtime}.
\end{proof}

\section{The WEIGHTED-TWOCHAIN Algorithm}\label{sec:4}

The previous method accommodates nonuniform service times and is therefore
relatively expensive computationally. In a uniform metric, all nontrivial
services take one time unit, allowing a simpler combinatorial approach.
It selects compatible \emph{pairs} and \emph{singletons} by maximum-weight perfect matching for each possible number of residual 2-chains.

A directed chain is a sequence of distinct request arcs in which the destination of each request, except the last, equals the source of the next. A 2-chain consists of two such requests; it may form a directed 2-cycle when the second returns to the first request's source. Throughout this section, the uniform metric means $d_{uv}=1$ for $u\ne v$ and zero otherwise, each request has distinct endpoints, and every service time $\sigma_\alpha=1$.

Instead of searching for a globally compatible order of all selected requests, we charge each independent block for a possible empty journey from the preceding block. This ensures that the blocks can be executed in any order. We therefore assign a conservative cost of two to a singleton block and three to a 2-chain: one unit for entry and one per request served. These costs are sufficient for any ordering of request-disjoint blocks, but need not equal the actual duration when consecutive blocks meet at a common location. The sole exception we exploit is an \emph{optional first block} $B$ starting at the server origin $o$, for which no entry travel is required; its cost is just $|B|\in\{1,2\}$. We also allow $B=\varnothing$. Enumerating these possibilities permits the weighted algorithm to handle requests originating at $o$ without changing the matching subroutine.

\subsection{Block costs and the time budget}

For a fixed first block $B$ (an ordered request sequence), let $S'=S\setminus\{\alpha:\alpha\text{ occurs in }B\}$ denote the unused request identities, and set $T'=T-|B|$. The empty first block has cost zero. We call $(c_2,c_1)$ admissible for this residual instance if
\begin{equation}
\begin{gathered}
2c_2+c_1\le |S'|,\\
3c_2+2c_1\le T',\\
c_2,c_1\in\mathbb Z_{\ge0}.
\end{gathered}
\label{eq:weighted-budget}
\end{equation}
These inequalities are sufficient to guarantee that the selected blocks can be served on time, not necessary conditions for an arbitrary feasible service order. In particular, the algorithm does not relax this test to exploit possible savings in empty travel between consecutive residual blocks.
For fixed $B$, it suffices to enumerate the integers
\[
0\le c_2\le\min\{\lfloor |S'|/2\rfloor,\lfloor T'/3\rfloor\}
\]
and, for each such integer, set
\begin{equation}\tag{20a}\label{eq:max-singletons}
c_1=\min\{|S'|-2c_2,\lfloor(T'-3c_2)/2\rfloor\}.
\end{equation}
Indeed, every collection with this number of 2-chains and fewer singleton blocks can be extended to exactly $c_1$ singletons by adding unused requests. The resulting collection still satisfies \eqref{eq:weighted-budget} and its revenue cannot decrease, because all revenues are nonnegative. Thus smaller singleton counts need not be enumerated. For each retained count pair, the algorithm uses maximum-weight perfect matching to choose $c_2$ disjoint 2-chains and $c_1$ singletons in $S'$. The selected first block is executed first, followed by the matching blocks in any order. The first block $B$ is enumerated in its directed service order, so a compatible ordered pair is included only if it starts at $o$.

\subsection{Selecting blocks by maximum-weight perfect matching}

To identify which requests can share a block without an empty drive, construct the undirected compatibility graph $G_{co}$, whose vertices are the input requests. Two distinct requests $\alpha$ and $\beta$ are adjacent if and only if they can form a 2-chain in at least one order; equivalently,

\[
\{\alpha,\beta\}\in E(G_{co})\quad\iff\quad f_\alpha=s_\beta\ \text{or}\ f_\beta=s_\alpha.
\]

Give this edge weight $w_\alpha+w_\beta$ and record a feasible service order; if both orders are feasible, choose either.

Fix a first block $B$ and a pair $(c_2,c_1)$ admissible for $(S',T')$. We need to choose exactly $c_2$ disjoint compatible pairs and $c_1$ singleton requests, leaving the rest unused. Dummy vertices will force these counts in a perfect matching. Construct an auxiliary undirected graph $G_{c_2}^{c_1}$ on the remaining requests. It has $|S'|$ real vertices, $c_1$ singleton dummy vertices, and $|S'|-2c_2-c_1$ discard dummy vertices.

Retain every edge of $G_{co}$ between real vertices, with its weight $w_\alpha+w_\beta$. Join each singleton dummy vertex to every real vertex $\alpha$ by an edge of weight $w_\alpha$. Join each discard dummy vertex to every real vertex by an edge of weight zero. There are no edges between dummy vertices.

 Each of the $c_1$ singleton dummies
must match a request selected as a singleton. Each of the
$|S'|-2c_2-c_1$ discard dummies must match a request that is not
selected. The remaining $2c_2$ request vertices must match each other,
forming precisely $c_2$ compatible pairs. Each request identity is matched once.

Compute a maximum-weight perfect matching in $G_{c_2}^{c_1}$. If the graph has no perfect matching, discard this count pair.

By Lemma~\ref{lem:5}, a maximum-weight perfect matching solves the residual block-selection problem exactly for fixed $(B,c_2,c_1)$. Enumerating all first blocks and the count pairs specified by \eqref{eq:max-singletons} therefore finds a highest-revenue candidate among all admissible block collections.

\Needspace{19\baselineskip}
\begin{breakablealgorithm}
\captionof{algorithm}{WEIGHTED-TWOCHAIN}\label{alg:2}
\small
\noindent\textbf{Input:} Uniform-metric requests $S$ with distinct endpoints and nonnegative revenues, origin $o$, deadline $T$.\par
\noindent\textbf{Output:} Feasible service sequence $\mathrm{ALG}$ and its revenue $W$.\par\smallskip
\AlgorithmLine{1}{0}{Set $T\leftarrow\lfloor T\rfloor$. If $S=\varnothing$ or $T=0$, return the empty sequence and revenue zero.}{}
\AlgorithmLine{2}{0}{If $T\ge2|S|$, serve all requests in any order and return the sequence and its revenue.}{}
\AlgorithmLine{3}{0}{Construct the compatibility graph. Initialize the best candidate to the empty sequence.}{}
\AlgorithmLine{4}{0}{\textbf{For} each first block $B$ (empty, a single request starting at $o$, or an ordered 2-chain starting at $o$):}{}
\AlgorithmLine{5}{1}{If $|B|>T$, proceed to the next first block. Set $S'=S\setminus\{\alpha:\alpha\text{ occurs in }B\}$ and $T'=T-|B|$.}{}
\AlgorithmLine{6}{1}{\textbf{For} each integer $c_2$ from zero to $\min\{\lfloor |S'|/2\rfloor,\lfloor T'/3\rfloor\}$:}{Set $c_1$ by \eqref{eq:max-singletons}.}
\AlgorithmLine{7}{2}{Build $G_{c_2}^{c_1}$ on $S'$ and compute a maximum-weight perfect matching, if one exists.}{}
\AlgorithmLine{8}{2}{If no perfect matching exists, proceed to the next value of $c_2$. Decode the matching into request-disjoint blocks.}{}
\AlgorithmLine{9}{2}{Form the candidate consisting of $B$ followed by the decoded blocks. Replace the best candidate if this candidate has greater revenue.}{}
\AlgorithmLine{10}{1}{\textbf{End for}.}{}
\AlgorithmLine{11}{0}{\textbf{End for}.}{}
\AlgorithmLine{12}{0}{Execute and return the best candidate and its revenue.}{}
\end{breakablealgorithm}

Steps 1 and 2 return optimal solutions whenever their respective termination conditions hold. After rounding the deadline down, no request can be served if $S=\varnothing$ or $T=0$, whereas all requests can be served within $2|S|$ time units, earning the maximum possible revenue.

\ClaimSpace
\begin{papertheorem}\label{thm:3}

WEIGHTED-TWOCHAIN runs in $O(n_{\mathrm{req}}^6)$ time under the unit-cost arithmetic model on the uniform-metric request representation. It also runs in polynomial bit time for binary-encoded rational revenues and deadline.

\end{papertheorem}

\begin{proof}
There are at most $1+n_{\mathrm{req}}+n_{\mathrm{req}}(n_{\mathrm{req}}-1)=O(n_{\mathrm{req}}^2)$ possible first blocks. For each, Step 6 enumerates at most $\lfloor |S'|/2\rfloor+1=O(n_{\mathrm{req}})$ choices of $c_2$ and computes $c_1$ by \eqref{eq:max-singletons}. The auxiliary matching graph has at most $2n_{\mathrm{req}}$ vertices and $O(n_{\mathrm{req}}^2)$ edges. Gabow's algorithm~\cite{ref9} solves maximum-weight perfect matching in a general graph with $p$ vertices and $q$ edges in $O(p(q+p\log p))$ time. If the auxiliary graph is empty, its empty matching is perfect. For a nonempty auxiliary graph, the number of vertices is even. To detect infeasibility using a routine that assumes a perfect matching exists, temporarily add every missing edge with weight $-M$, where $M$ is one plus the sum of the original (nonnegative) edge weights. A perfect matching using an added edge then has negative weight, whereas every original perfect matching has nonnegative weight. Thus the routine either finds an original maximum-weight perfect matching or certifies that no original perfect matching exists. The completed graph still has $O(n_{\mathrm{req}}^2)$ edges. Consequently a matching call takes $O(n_{\mathrm{req}}^3)$ time. Constructing the graph, decoding a matching, and evaluating the candidate need at most $O(n_{\mathrm{req}}^2)$ additional operations per choice. The total time is therefore $O(n_{\mathrm{req}}^2\cdot n_{\mathrm{req}}\cdot n_{\mathrm{req}}^3)=O(n_{\mathrm{req}}^6)$; the empty input is handled separately. Here the uniform metric is implicit: travel times are determined by equality of location labels. If an explicit physical graph is also supplied and must be read, add its input-reading cost.

For bit complexity, the rational revenues may be multiplied by the product of their positive denominators, which has polynomial encoding length, to obtain integer revenues without changing any comparison of candidate weights. The original auxiliary edge weights are then zero, integer revenues, or sums of two such integers; the artificial penalty weights also have polynomial encoding length. The weighted matching algorithm and the remaining exact arithmetic operations take polynomial bit time; the stated sixth-power bound counts arithmetic and graph operations, not individual bit operations.
\end{proof}

\section{Analysis of WEIGHTED-TWOCHAIN}\label{sec:5}

We first verify that a
perfect matching is exactly a feasible collection of blocks of the
specified counts and that these blocks can always be executed within
the conservative time budget. We then transform an arbitrary optimal
schedule into a competing collection of one- and two-request blocks
whose revenue is at least two-thirds of optimum.

\ClaimSpace
\begin{paperlemma}\label{lem:5}

For each fixed first block $B$, perfect matchings in $G_{c_2}^{c_1}$ on $S'$ and request-disjoint collections of exactly $c_2$ residual 2-chains and $c_1$ residual singleton blocks can be converted into one another. The conversions preserve the revenue of the residual blocks.

\end{paperlemma}

\begin{proof}

Let $n_{\mathrm{req}}'=|S'|$. There are $c_1+(n_{\mathrm{req}}'-2c_2-c_1)=n_{\mathrm{req}}'-2c_2$ dummy vertices. They have no mutual edges, so every dummy must be paired with a distinct real request vertex in any perfect matching. Exactly $2c_2$ real vertices remain, and the matching pairs them into $c_2$ compatibility edges. Each such edge represents a valid 2-chain in its recorded order. The $c_1$ singleton dummies are paired with exactly $c_1$ individually served requests; the remaining dummies are paired with discarded requests.

Because every real vertex has exactly one matching edge, no request occurs in two blocks. A compatibility edge has weight equal to the sum of the revenues of its two requests, a singleton-dummy edge has weight equal to the corresponding request revenue, and a discard edge has weight zero. Thus the matching weight equals the revenue of the decoded collection.

Conversely, start with any request-disjoint collection of exactly $c_2$ 2-chains and $c_1$ singletons. Match each pair of requests in a 2-chain to each other, match the singleton requests to distinct singleton dummies, and match every unselected request to a distinct discard dummy. All vertices are covered, so the result is a perfect matching of exactly the collection's revenue.

\end{proof}

The conservative block costs also bound the duration of the resulting schedule.

\ClaimSpace
\begin{paperlemma}\label{lem:6}

The service sequence returned by WEIGHTED-TWOCHAIN contains no repeated request and takes at most $T$ time units to execute, including when its first block begins at $o$.

\end{paperlemma}

\begin{proof}
All requests in $B$ are removed before the matching construction, and Lemma~\ref{lem:5} ensures that the residual blocks are request-disjoint. If $B\ne\varnothing$, it starts at $o$ and takes exactly $|B|$ time units; otherwise its duration is zero. Every residual 2-chain needs two service units and at most one entry unit, and every residual singleton needs one service unit and at most one entry unit. Thus the complete execution takes at most $|B|+3c_2+2c_1\le T$ by \eqref{eq:weighted-budget}.
\end{proof}

To obtain a comparison solution representable by the matching graph, we transform an optimal service sequence into blocks of at most two requests. Deleting one residue class modulo three in each optimal chain does this while retaining at least two-thirds of its revenue. The analysis also accommodates schedules whose first request starts at the origin.

\ClaimSpace
\begin{papertheorem}\label{thm:4}

WEIGHTED-TWOCHAIN is an $O(n_{\mathrm{req}}^6)$-time (unit-cost arithmetic) $2/3$-approximation algorithm for uniform-metric instances with nonnegative rational revenues and distinct request endpoints. Parallel and origin-starting requests are allowed. Its output satisfies

\begin{equation}
W\ge\frac23W^{*}.
\label{eq:weighted-ratio}
\end{equation}

\end{papertheorem}

\begin{proof}
Feasibility and polynomial running time follow from Lemma~\ref{lem:6} and Theorem~\ref{thm:3}. The empty instance and deadlines $T<1$ are immediate. For $T\ge2|S|$, serving every request is optimal. If $W^*=0$, the claim follows from nonnegativity of revenue. Otherwise fix a nonempty optimal schedule for the remaining instances, and partition it into maximal chains $C_1^*,\ldots,C_{c^*}^*$. Write $\ell_j^*=|C_j^*|$; then $\sum_jw(C_j^*)=W^*$. Set $\varepsilon_{o}=1$ if the first optimal request starts at $o$, and $\varepsilon_{o}=0$ otherwise. Since every chain after the first requires an empty drive, and the first requires one exactly when $\varepsilon_o=0$, we have
\begin{equation}
\sum_{j=1}^{c^*}(\ell_j^*+1)-\varepsilon_o\le T.
\label{eq:weighted-opt}
\end{equation}

For each chain $C^*=(\alpha_1,\ldots,\alpha_\ell)$, consider the three schemes that delete positions congruent to $i$ modulo three, for $i\in\{0,1,2\}$. Each scheme leaves maximal contiguous blocks of size at most two. If $d_i$ requests are deleted and $b_i$ nonempty blocks remain, then $b_i\le d_i+1$, and the conservative cost of the surviving blocks is
\begin{equation}
(\ell-d_i)+b_i\le\ell+1.
\label{eq:delete-time}
\end{equation}
The three deletion sets partition the chain. Thus their revenues sum
to $w(C^*)$ and the smallest is at most $w(C^*)/3$. Delete that class
and denote the set of surviving requests by $R(C^*)$. Then
\begin{equation}
 w(R(C^*))\ge\tfrac23 w(C^*).
 \label{eq:delete-profit}
\end{equation}
Choose a minimum-revenue deletion class separately for each optimal chain.

\emph{Accounting for the first optimal chain.} If OPT's first request does not start at $o$, the original schedule requires an initial unit-time empty drive, and each subsequent maximal chain requires one too. In this case, summing \eqref{eq:delete-time} gives total cost at most $\sum_j(\ell_j^*+1)\le T$ by \eqref{eq:weighted-opt}. The resulting block collection is a candidate for the algorithm with $B=\varnothing$.

Now suppose OPT's first request starts at $o$. The first optimal chain $C_1^*$ of length $\ell_1^*$ requires exactly $\ell_1^*$ service units and no initial empty drive; every later maximal chain requires at least one entry unit. Consider the selected residue-class deletion for $C_1^*$, with $d$ deleted requests and $b$ surviving blocks.

If its first request is deleted, the deleted prefix ensures $b\le d$. Hence the usual conservative cost, $(\ell_1^*-d)+b$, is at most $\ell_1^*$, and we again choose $B=\varnothing$.

Otherwise, its first request survives and belongs to a first surviving block $B$ starting at $o$, with $|B|\in\{1,2\}$. The algorithm explicitly enumerates this block. It incurs no entry cost, so the first chain's \emph{adjusted} conservative cost is
\[
(\ell_1^*-d)+b-1\le\ell_1^*.
\]
The remaining surviving blocks from this chain, and all surviving blocks from later chains, can be executed after $B$ using the standard conservative costs. In either case the complete retained collection has adjusted cost at most
\[
\ell_1^*+\sum_{j=2}^{c^*}(\ell_j^*+1)\le T.
\]
Its revenue is at least $2W^*/3$ by \eqref{eq:delete-profit}.

If no special first block is needed, the algorithm enumerates $B=\varnothing$; otherwise it enumerates the first retained block starting at $o$. In either case, the other blocks define admissible residual counts $(c_2,c_1)$ for $(S',T')$. The algorithm enumerates this value of $c_2$. If the comparison collection has fewer singletons than the value in \eqref{eq:max-singletons}, add unused requests as singletons until equality holds. The extended collection is still admissible and earns at least as much revenue. By Lemma~\ref{lem:5}, it corresponds to a perfect matching in the auxiliary graph for the enumerated counts, with the same residual revenue. The maximum-weight perfect matching is at least as valuable. Hence the algorithm returns revenue at least $2W^*/3$.
\end{proof}

\ClaimSpace
\begin{paperproposition}\label{prop:weighted-tight}
The approximation guarantee $2/3$ of WEIGHTED-TWOCHAIN is tight for this algorithm, even with unit revenues.
\end{paperproposition}

\begin{proof}
Consider five distinct locations $o,a,b,c,d$, with server origin $o$, the three unit-revenue requests $a\to b$, $b\to c$, and $c\to d$, and deadline $T=4$. The optimal route drives empty from $o$ to $a$ and then serves all three requests consecutively. It has duration four and revenue three.

No request starts at $o$, so the only first block enumerated by WEIGHTED-TWOCHAIN is $B=\varnothing$. To retain all three requests, its residual block collection would have to contain either a 2-chain and a singleton, with conservative cost $3+2=5$, or three singletons, with cost $6$. Both violate \eqref{eq:weighted-budget}. The algorithm can retain two requests, for instance the compatible pair $(a\to b,b\to c)$, whose conservative cost is three. Thus its revenue is exactly two and its ratio is $2/3$. This tightness concerns WEIGHTED-TWOCHAIN, not the best achievable approximation ratio for the problem.
\end{proof}

\section{Inapproximability}\label{sec:8}

The approximation guarantees above are complemented by a hardness bound. Even for uniform travel times and unit revenues, the problem has no polynomial-time approximation scheme unless $P=NP$. The following theorem gives an explicit upper limit on achievable approximation ratios. Its proof is given in \ref{app:hardness}.

\begin{papertheorem}\label{thm:7}
Unless $P=NP$, for every fixed $\rho>823/824$, there is no deterministic
polynomial-time $\rho$-approximation algorithm for the uniform unit-revenue Dial-a-Ride problem.
Equivalently, no deterministic polynomial-time algorithm achieves an
approximation factor strictly below $824/823$. This holds even without parallel requests, and thus
excludes a deterministic PTAS.
\end{papertheorem}

The result also applies to the weighted uniform and general symmetric models.

\section{Conclusion}\label{sec:conclusion}
The configuration method achieves $1-e^{-1/2}-\varepsilon$ for the general symmetric model with shortest-path empty repositioning and prescribed request-service times at least the corresponding shortest distances. This encompasses both direct service and permitted loaded detours. Uniform travel times admit the stronger $2/3$ approximation for arbitrary revenues with distinct request endpoints. The configuration algorithm is polynomial for each fixed accuracy parameter, but its dependence on that parameter is large.

\appendix
\section{Detailed Proof of the Inapproximability Bound}\label{app:hardness}
We prove Theorem~\ref{thm:7} by reducing the quantitative asymmetric $(1,2)$-TSP gap of Karpinski and Schmied~\cite{ref7,ref11} to directed path cover and then to uniform Dial-a-Ride.

\subsection{A quantitative asymmetric $(1,2)$-TSP hardness gap}
\label{sec:sourcegap}
An asymmetric $(1,2)$-TSP instance has a set of $N$ cities and a cost
$d(u,v)\in\{1,2\}$ for every ordered pair of distinct cities. Its goal is
a minimum-cost directed Hamiltonian cycle; write $C^*$ for its optimum
cost. Each tour has $N$ arcs and hence costs at least $N$.

\begin{paperlemma}
\label{lem:quant_atsp}
For every sufficiently small fixed rational $\varepsilon>0$, it is
NP-hard to distinguish the following two cases for an asymmetric
$(1,2)$-TSP instance on $N$ cities:
\begin{equation}\label{eq:atsp_direct_gap}
\begin{aligned}
\text{YES:}\quad C^*&\le N+\varepsilon N,\\
\text{NO:}\quad C^*&\ge N+\bigl(\tfrac1{206}-\varepsilon\bigr)N.
\end{aligned}
\end{equation}
\end{paperlemma}
\begin{proof}
We use the quantitative construction of Karpinski and Schmied~\cite{ref7,ref11},
which specifies both an additive tour-cost gap and the number of cities.

Fix a sufficiently small constant $\delta>0$ and a positive integer
$k$.  Theorems~1 and~3(1) of~\cite{ref7}, with the fixed-parameter
amplification in the proof of its Corollary~1, yield an NP-hard
YES/NO family of asymmetric $(1,2)$-ATSP instances.  Each constructed
instance has size parameters $\nu\ge1$ and $q_{\mathrm{aux}}\ge1$ such
that
\begin{equation}\label{eq:KS_quoted_source}
\begin{gathered}
N=206\nu+q_{\mathrm{aux}},\qquad
0<q_{\mathrm{aux}}\le\frac{12\nu}{k},\\
\text{YES:}\quad C^*\le N+\delta\nu,\qquad
\text{NO:}\quad C^*\ge N+(1-\delta)\nu.
\end{gathered}
\end{equation}
Here $q_{\mathrm{aux}}$ counts the cities beyond $206\nu$; the source
report~\cite{ref11} denotes this overhead by $n+1$.

The vertex families in Section~5 of~\cite{ref11} give
\begin{equation}\label{eq:KS_city_count}
\underbrace{126\nu+54\nu+18\nu}_{\text{three-vertex components}}
+\underbrace{6\nu}_{\text{internal cities}}
+\underbrace{2\nu+q_{\mathrm{aux}}}_{\text{joining cities}}
=206\nu+q_{\mathrm{aux}}=N.
\end{equation}
Shared joining cities are counted once. A Hamiltonian tour uses $N$ arcs;
if $t$ have cost two, its total cost is
\[
(N-t)+2t=N+t.
\]
Hence $C^*-N$ equals the minimum number of cost-two arcs in a tour.

The fixed-parameter amplification in the proof of Corollary~1 of~\cite{ref7,ref11}
gives $q_{\mathrm{aux}}/\nu\le12/k$.  For our chosen
$\delta$, take $k\ge12/\delta$.  It follows that
\begin{equation}\label{eq:KS_relative_size}
0<q_{\mathrm{aux}}\le\delta\nu,\qquad
206\nu\le N\le(206+\delta)\nu.
\end{equation}
The cited proof preserves the NP-hard YES/NO separation under this
fixed-parameter amplification.  Since $k$ depends only on $\delta$,
the resulting reduction remains polynomial-time.

Finally, choose $0<\delta\le\varepsilon<1/206$.  As $\nu\le N$, the
YES bound in~\eqref{eq:KS_quoted_source} gives
$C^*\le N+\varepsilon N$.  In the NO case,
$\nu\ge N/(206+\delta)$, and
\[
\frac{1-\delta}{206+\delta}
=\frac1{206}-\frac{207\delta}{206(206+\delta)}
\ge\frac1{206}-\delta
\ge\frac1{206}-\varepsilon.
\]
Consequently $C^*\ge N+(1/206-\varepsilon)N$, as claimed.
\end{proof}

\subsection{From ATSP to minimum directed path cover}
For a loopless digraph $H=(U,A)$, a \emph{directed path cover} is a
family of vertex-disjoint simple directed paths, including singleton
paths, that together contain all vertices of $H$. Write $p(H)$ for the
minimum number of paths in such a cover.

Given a $(1,2)$-ATSP instance on city set $U$, let $H$ have vertex set
$U$ and precisely those arcs with ATSP cost one. Thus $N=|U|$.

\begin{paperlemma}\label{lem:atsp_path_identity}
For every asymmetric $(1,2)$-ATSP instance with $N\ge2$ cities,
\begin{equation}\label{eq:hardness_pathcost_identity}
p(H)=\max\{1,C^*-N\}.
\end{equation}
\end{paperlemma}
\begin{proof}
Let $r=C^*-N$; it is the minimum possible number of cost-two arcs in a
Hamiltonian cycle. If $r\ge1$, deleting these $r$ arcs from an optimal
tour leaves $r$ vertex-disjoint directed paths, each using only
cost-one arcs. If $r=0$, deleting an arbitrary arc from the cost-one
Hamiltonian cycle leaves a single cost-one directed path. Therefore
$p(H)\le\max\{1,r\}$.

Conversely, take a path cover with $q=p(H)$ paths. Together the paths
contain exactly $N-q$ cost-one arcs. Connecting their ends to their
successors cyclically uses $q$ additional arcs, each of cost at most
two, and yields a Hamiltonian cycle (for $q=1$, just close its unique
path). Consequently $C^*\le(N-q)+2q=N+q$, so $r\le q$. Since $q\ge1$,
$\max\{1,r\}\le q$. Combining the bounds proves the identity.
\end{proof}

\begin{paperlemma}\label{lem:17}
For every sufficiently small fixed rational $\varepsilon>0$, it is
NP-hard to distinguish loopless digraphs $H=(U,A)$, $N=|U|$, with
\begin{equation}\label{eq:hardness_path_gap}
\text{YES: }p(H)\le b:=\lceil\varepsilon N\rceil+1,\qquad
\text{NO: }p(H)\ge s:=\bigl(\tfrac1{206}-\varepsilon\bigr)N.
\end{equation}
\end{paperlemma}
\begin{proof}
Apply the construction of Lemma~\ref{lem:quant_atsp} and retain
precisely its cost-one arcs. The construction is polynomial, and the
result is a simple loopless digraph. In the YES case,
Lemma~\ref{lem:atsp_path_identity} gives
$p(H)\le\max\{1,\varepsilon N\}\le b$.
In the NO case it gives $p(H)\ge C^*-N\ge s$.
\end{proof}

\subsection{From directed path cover to uniform Dial-a-Ride}
\paragraph{Construction}
Fix any loopless digraph $H=(U,A)$ with $N=|U|$ and a positive integer
$b$. For each source vertex $v\in U$ create two distinct physical
locations $v^-$ and $v^+$. Add a server origin $o$ and a terminal
location $z$, distinct from one another and from the other $2N$
locations. Every trip between distinct physical locations takes one
unit of time, whether the server is empty or loaded.

Create the following \emph{unit-revenue, unit-duration} requests:
\begin{center}\small
\begin{tabular}{lll}\toprule
Type & Pickup $\to$ delivery & One request for each\\\midrule
Vertex & $v^-\to v^+$ & Vertex $v\in U$\\
Connecting & $u^+\to v^-$ & Arc $u\to v\in A$\\
Terminal & $v^+\to z$ & Vertex $v\in U$\\\bottomrule
\end{tabular}\end{center}
Vertex requests encode the source vertices, and connecting requests
encode the source arcs. Terminal requests supply the final reward on
each source path. No request starts at $o$ or $z$. All ordered endpoint
pairs are distinct, and there are $2N+|A|$ requests. Set the deadline
to
\begin{equation}\label{eq:hardness_deadline}
T=2N+b.
\end{equation}
Thus the Dial-a-Ride instance has $2N+2$ physical locations and is
constructed in polynomial time. Arcs of $H$ determine which connecting
requests exist; they do not restrict travel between physical locations.

\begin{figure}[H]\centering
\begin{tikzpicture}[every node/.style={font=\small}, >=stealth]
\node[anchor=east] at (-.4,1.0) {Source:};
\foreach \x/\lab in {0.7/u,3.9/v,7.1/w} {\node[circle,draw,inner sep=3pt] (src\lab) at (\x,1.0) {$\lab$};}
\draw[->] (srcu)--(srcv);\draw[->] (srcv)--(srcw);
\foreach \x/\id/\lab in {0/a/u^-,1.6/b/u^+,3.2/c/v^-,4.8/d/v^+,6.4/e/w^-,8.0/f/w^+,9.6/g/z} {\node[circle,draw,minimum size=7mm,inner sep=1pt] (\id) at (\x,0) {$\lab$};}
\foreach \a/\b in {a/b,c/d,e/f} {\draw[->,thick,blue!65!black] (\a)--(\b);}
\foreach \a/\b in {b/c,d/e} {\draw[->,thick,teal!70!black] (\a)--(\b);}
\draw[->,thick,orange!75!black] (f)--(g);
\draw[thick,blue!65!black] (0.7,-.7)--(1.4,-.7) node[right,black]{Vertex};
\draw[thick,teal!70!black] (3.7,-.7)--(4.4,-.7) node[right,black]{Connecting};
\draw[thick,orange!75!black] (7,-.7)--(7.7,-.7) node[right,black]{Terminal};
\end{tikzpicture}
\caption{A source path with three vertices gives a chain of six service requests. Only the service requests are drawn; the initial empty drive is omitted.}\label{fig:hardness-path}
\end{figure}
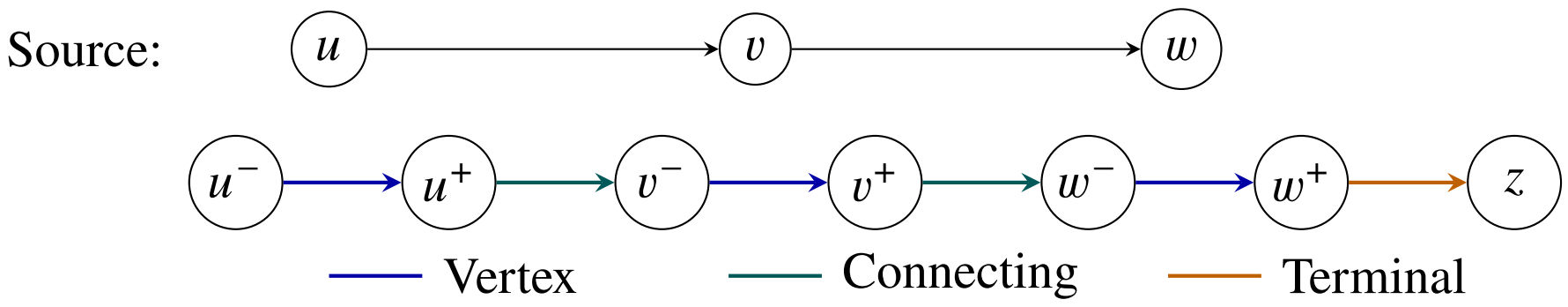

\paragraph{Example}
A source path $u\to v\to w$ corresponds to the six consecutive services
\[
u^-\to u^+\to v^-\to v^+\to w^-\to w^+\to z.
\]
The initial empty drive from $o$ to $u^-$ takes one unit. Together with
six unit services, the chain takes seven time units and earns six units
of revenue, as illustrated in Figure~\ref{fig:hardness-path}.

\paragraph{YES case}
If $p(H)\le b$, let $q\le b$ directed paths cover $H$. For each path
$v_1\to\cdots\to v_\ell$, drive empty to $v_1^-$, serve the $\ell$
vertex requests and $\ell-1$ connecting requests alternately, and
finish with the terminal request $v_\ell^+\to z$. This serves $2\ell$
requests in $2\ell+1$ time units, including its initial empty drive.
Between source paths the vehicle moves empty from $z$ to the next
$v_1^-$. All requests used by different paths have distinct identities,
and the paths partition $U$. The combined schedule therefore serves
$2N$ requests in $2N+q\le2N+b=T$ time. With $W^*$ denoting optimal
Dial-a-Ride revenue, we have
\begin{equation}\label{eq:hardness_yes_values}
W^*_{\mathrm{YES}}\ge2N.
\end{equation}

\paragraph{NO case: counting arbitrary schedules}
We bound an arbitrary feasible schedule. It suffices to consider a sequence of
distinct rewarded services with shortest empty drives between them:
repeated or unrewarded loaded moves can be replaced by empty travel
without increasing time, and all revenue is collected at most once
per request identity.

Let $k_{\mathrm v}$ be the number of served vertex requests,
$k_{\mathrm{nv}}$ the number of served connecting and terminal requests,
and $k_{\mathrm{serv}}=k_{\mathrm v}+k_{\mathrm{nv}}$. Break the service
sequence into $c$ maximal nonempty \emph{service blocks}, inserting a
boundary when the end of one served request differs from the start of
the next. Thus the service requests within a block have no empty drive
between them; an empty drive is needed to enter each block. Set $c=0$
for the empty sequence.

\begin{paperlemma}\label{lem:18}
Every feasible schedule for the constructed instance satisfies
\begin{align}
k_{\mathrm v}+k_{\mathrm{nv}}+c&\le T,
\label{eq:hardness_count_time}\\
k_{\mathrm{nv}}&\le k_{\mathrm v}+c,
\label{eq:hardness_count_alternate}\\
p(H)&\le N-k_{\mathrm v}+c.
\label{eq:hardness_count_cover}
\end{align}
\end{paperlemma}
\begin{proof}
Each served request takes one time unit. Because no request starts at
$o$, the first block requires an initial empty drive. By maximality of
the blocks, the next block begins at a location different from the
preceding block's last delivery, so every later block also needs an
empty drive. All these drives cost one. This proves
\eqref{eq:hardness_count_time}.

Two nonvertex requests cannot be consecutive within a block: a
connecting request ends at a minus location, from which only a vertex
request can start; a terminal request ends at $z$, where no request
starts. Hence a block with $j$ vertex requests has at most $j+1$
nonvertex requests, including when $j=0$. Summation over all blocks
gives~\eqref{eq:hardness_count_alternate}.

Within a block, list its served vertex requests in order as those
belonging to $v_1,\ldots,v_j$. Between successive vertex requests
there must be exactly one connecting request
$v_i^+\to v_{i+1}^-$. Its presence means that
$v_i\to v_{i+1}\in A$. Thus, if $j\ge1$, these vertices form a directed
simple path of $H$. Across blocks, the resulting paths are disjoint
because each vertex request is served at most once. They cover exactly
$k_{\mathrm v}$ source vertices and number at most $c$. Adding the
$N-k_{\mathrm v}$ uncovered vertices as singleton paths yields a path
cover of size at most $N-k_{\mathrm v}+c$, proving
\eqref{eq:hardness_count_cover}.
\end{proof}

Suppose now that $p(H)\ge s$. The third inequality of
Lemma~\ref{lem:18} gives $k_{\mathrm v}\le N-s+c$. The first two give
two bounds on $k_{\mathrm{serv}}$:
\begin{align}
k_{\mathrm{serv}}&\le T-c=2N+b-c,
\label{eq:hardness_u_budget}\\
k_{\mathrm{serv}}&\le2k_{\mathrm v}+c
\le2N-2s+3c.
\label{eq:hardness_u_structure}
\end{align}
Multiply the first by three and add the second. The unknown number
$c$ of service blocks cancels:
\[
4k_{\mathrm{serv}}\le
3(2N+b-c)+(2N-2s+3c)=8N+3b-2s.
\]
This proves, for every NO-case schedule,
\begin{equation}\label{eq:hardness_u_upper}
W^*_{\mathrm{NO}}\le2N+\frac{3b}{4}-\frac{s}{2}.
\end{equation}

\subsection{The ratio $823/824$ and the complexity conclusion}
 By Lemma~\ref{lem:17}, for every sufficiently small
fixed rational $\varepsilon>0$ we can use
\[
b=\lceil\varepsilon N\rceil+1\le\varepsilon N+2,
\qquad s=\bigl(\tfrac1{206}-\varepsilon\bigr)N.
\]
Equations~\eqref{eq:hardness_yes_values} and
\eqref{eq:hardness_u_upper} imply
\begin{align}
\frac{W^*_{\mathrm{NO}}}{2N}
&\le1+\frac{3b}{8N}-\frac{s}{4N}
\label{eq:hardness_u_gap}\\
&\le1+\frac{3\varepsilon}{8}+\frac{3}{4N}
-\frac{1}{824}+\frac{\varepsilon}{4}
=\frac{823}{824}+\frac{5\varepsilon}{8}+\frac{3}{4N}.
\label{eq:hardness_u_limit}
\end{align}
\begin{proof}[Proof of Theorem~\ref{thm:7}]
Suppose a deterministic polynomial-time algorithm achieves a fixed
approximation ratio $\rho>823/824$. Choose a rational number $\rho'$
with $823/824<\rho'<\rho$, and then choose a fixed rational
$\varepsilon>0$ small enough that
$823/824+5\varepsilon/8<\rho'$. By
\eqref{eq:hardness_u_limit}, for all sufficiently large $N$ every
NO-case instance constructed above has
$W^*_{\mathrm{NO}}<2\rho'N$, whereas every YES-case instance
has $W^*_{\mathrm{YES}}\ge2N$ and the assumed algorithm returns at
least $2\rho N>2\rho'N$. Comparing its returned revenue with
$2\rho'N$ would therefore distinguish the NP-hard cases of
Lemma~\ref{lem:17} in polynomial time.

For fixed $\varepsilon$, the finitely many smaller input sizes $N$ can
be decided by exhaustive search in constant time with respect to the
unbounded input size. Thus ignoring them does not affect NP-hardness.
We conclude that $P=NP$, a contradiction. A deterministic PTAS would,
for a sufficiently small fixed approximation error, have ratio
strictly greater than $823/824$, and is therefore excluded as well.
\end{proof}

\section{A Complete CONFIGURATION Example}\label{app:configuration-example}
We illustrate skeleton selection, auxiliary graph construction, tree packing,
and configuration enumeration.

\paragraph{A five-request example}

\begin{figure}[H]\centering
\resizebox{0.77\linewidth}{!}{%
\begin{tikzpicture}[x=1cm,y=1cm,>=stealth,
  loc/.style={circle,draw=black,fill=white,minimum size=8mm,inner sep=0pt,font=\normalsize},
  req/.style={->,draw=black,line width=.8pt},
  lab/.style={fill=white,inner sep=2pt,font=\small},
  coord/.style={font=\small,inner sep=1pt}]
\node[loc] (A) at (0,0) {$A$};
\node[loc] (B) at (3,0) {$B$};
\node[loc] (C) at (6,0) {$C$};
\node[loc] (D) at (9,0) {$D$};
\node[loc] (o) at (9,-1.8) {$o$};
\node[coord,below] at (A.south) {$1$};
\node[coord,below] at (B.south) {$2$};
\node[coord,below] at (C.south) {$3$};
\node[coord,below] at (D.south) {$4$};
\node[coord,below] at (o.south) {$0$};
\draw[req] (A) -- node[lab,above] {$r_{AB}\;(4)$} (B);
\draw[req] (B) -- node[lab,above] {$r_{BC}\;(3)$} (C);
\draw[req] (C) -- node[lab,above] {$r_{CD}\;(3)$} (D);
\draw[req] (A) to[bend left=30] node[lab,above,pos=.5] {$r_{AC}\;(5)$} (C);
\draw[req] (C) to[bend left=30] node[lab,below,pos=.5] {$r_{CA}\;(2)$} (A);
\end{tikzpicture}

}
\caption{The five-request instance. Each directed edge is a request, labelled by its identity and revenue. The separate origin $o$ has no incident request; empty travel is not drawn.}\label{fig:requests}
\end{figure}
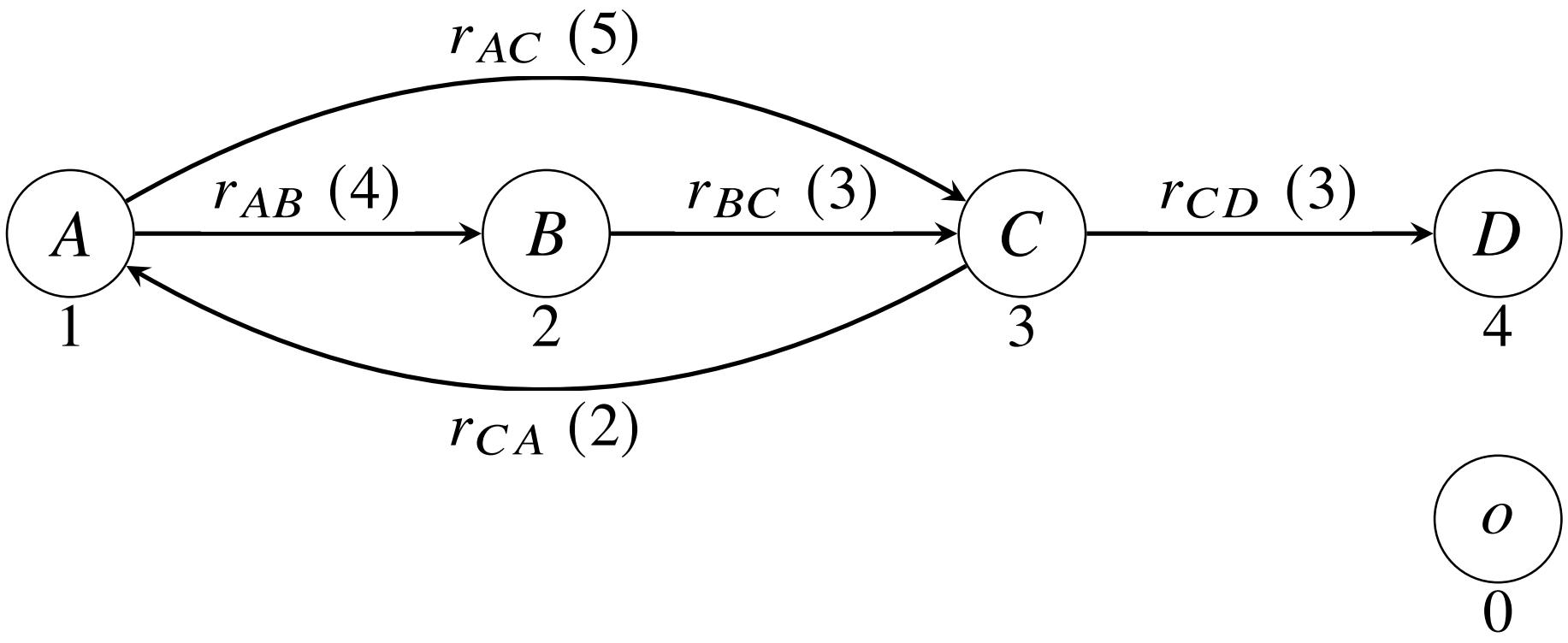

Let the locations $o,A,B,C,D$ lie on a line at coordinates $0,1,2,3,4$, respectively. Write $p_u$ for the coordinate of location $u$ and set $d_{uv}=|p_u-p_v|$. The drawings below are schematic: their node placements do not encode these numerical distances. The travel times satisfy the triangle inequality. The origin is $o$, the budget is $T=8$, and the five requests in Fig.~\ref{fig:requests} have revenues

\[
w_{AB}=4,\quad w_{BC}=3,\quad w_{AC}=5,\quad w_{CA}=2,\quad w_{CD}=3.
\]

Consider the enumerated skeleton consisting, in order, of the optional interval from $o$ to $C$, the forced service of $r_{CA}$, and the optional interval from $A$ to $D$. Thus $H=\{r_{CA}\}$, $J=2$, $(u_1,v_1)=(o,C)$, and $(u_2,v_2)=(A,D)$. Its baseline and residual budgets are

\[
\begin{gathered}
t_1^{\mathrm{base}}=t_2^{\mathrm{base}}=3,\quad T_{\mathrm{base}}=t_1^{\mathrm{base}}+d_{CA}+t_2^{\mathrm{base}}=3+2+3=8, \\
T_{\mathrm{rem}}=0,\quad B_1=B_2=0.
\end{gathered}
\]

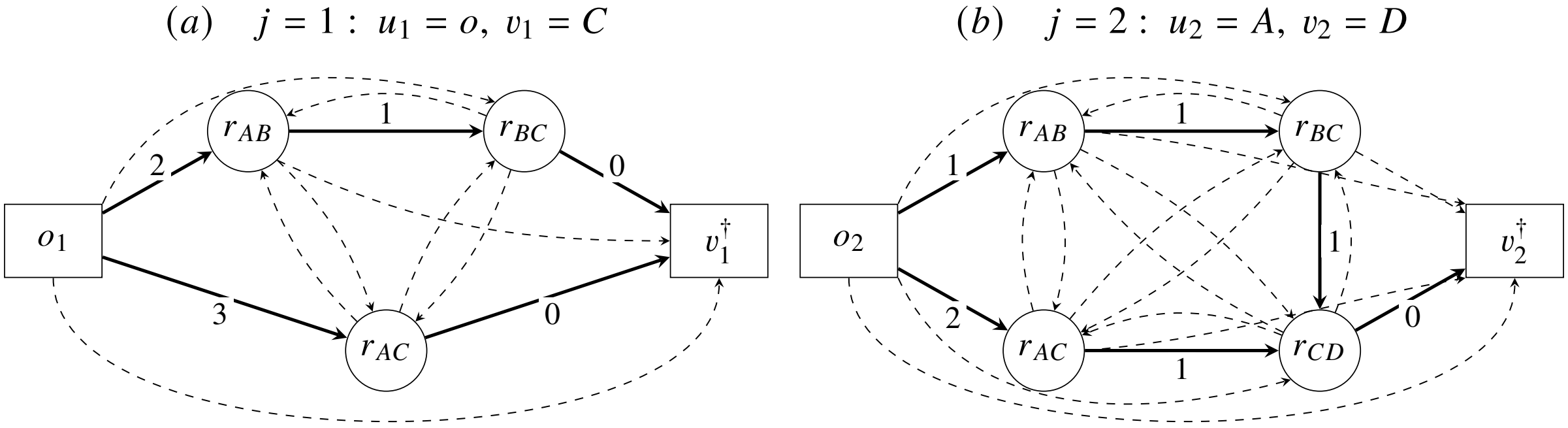
\begin{figure}[H]\centering
\begin{minipage}[t]{0.49\linewidth}
\centering\small $(a)\quad j=1:\ u_1=o,\ v_1=C$\par\vspace{1.5mm}
\resizebox{\linewidth}{!}{%
\begin{tikzpicture}[x=1cm,y=1cm,>=stealth,
  real/.style={circle,draw=black,fill=white,minimum size=10mm,inner sep=0pt,font=\normalsize},
  formal/.style={rectangle,draw=black,fill=white,minimum width=12mm,minimum height=9mm,inner sep=2pt,font=\normalsize},
  zero/.style={->,draw=black,dashed,line width=.45pt},
  flow/.style={->,draw=black,line width=1.15pt},
  cost/.style={fill=white,inner sep=2pt,font=\small},
  panel/.style={font=\normalsize,anchor=west}]

\node[formal] (o1) at (0,0) {$o_1$};
\node[formal] (v1) at (8.2,0) {$v_1^\dagger$};
\node[real] (ab1) at (2.4,1.35) {$r_{AB}$};
\node[real] (bc1) at (5.8,1.35) {$r_{BC}$};
\node[real] (ac1) at (4.1,-1.35) {$r_{AC}$};
\draw[zero] (o1.north east) to[out=65,in=165] (bc1.north west);
\draw[zero] (o1.south) .. controls (0,-2.8) and (8.2,-2.8) .. (v1.south);
\draw[zero] (bc1) to[bend right=22] (ab1);
\draw[zero] (ab1) to[bend left=13] (ac1);
\draw[zero] (ac1) to[bend left=13] (ab1);
\draw[zero] (bc1) to[bend left=13] (ac1);
\draw[zero] (ac1) to[bend left=13] (bc1);
\draw[zero] (ab1.south east) to[out=-25,in=180] (v1.west);
\draw[flow] (o1) -- node[cost,above,pos=.50] {$2$} (ab1);
\draw[flow] (ab1) -- node[cost,above] {$1$} (bc1);
\draw[flow] (bc1) -- node[cost,above,pos=.52] {$0$} (v1);
\draw[flow] (o1) -- node[cost,below,pos=.48] {$3$} (ac1);
\draw[flow] (ac1) -- node[cost,below,pos=.52] {$0$} (v1);
\end{tikzpicture}}
\end{minipage}\hfill
\begin{minipage}[t]{0.49\linewidth}
\centering\small $(b)\quad j=2:\ u_2=A,\ v_2=D$\par\vspace{1.5mm}
\resizebox{\linewidth}{!}{%
\begin{tikzpicture}[x=1cm,y=1cm,>=stealth,
  real/.style={circle,draw=black,fill=white,minimum size=10mm,inner sep=0pt,font=\normalsize},
  formal/.style={rectangle,draw=black,fill=white,minimum width=12mm,minimum height=9mm,inner sep=2pt,font=\normalsize},
  zero/.style={->,draw=black,dashed,line width=.45pt},
  flow/.style={->,draw=black,line width=1.15pt},
  cost/.style={fill=white,inner sep=2pt,font=\small},
  panel/.style={font=\normalsize,anchor=west}]

\node[formal] (o2) at (0,0) {$o_2$};
\node[formal] (v2) at (8.2,0) {$v_2^\dagger$};
\node[real] (ab2) at (2.4,1.35) {$r_{AB}$};
\node[real] (bc2) at (5.8,1.35) {$r_{BC}$};
\node[real] (ac2) at (2.4,-1.35) {$r_{AC}$};
\node[real] (cd2) at (5.8,-1.35) {$r_{CD}$};
\draw[zero] (o2.north east) to[out=65,in=165] (bc2.north west);
\draw[zero] (o2.south east) to[out=-65,in=195] (cd2.south west);
\draw[zero] (o2.south) .. controls (0,-2.8) and (8.2,-2.8) .. (v2.south);
\draw[zero] (bc2) to[bend right=22] (ab2);
\draw[zero] (ab2) to[bend left=15] (ac2);
\draw[zero] (ac2) to[bend left=15] (ab2);
\draw[zero] (ab2) to[bend left=12] (cd2);
\draw[zero] (cd2) to[bend left=12] (ab2);
\draw[zero] (bc2) to[bend left=12] (ac2);
\draw[zero] (ac2) to[bend left=12] (bc2);
\draw[zero] (cd2) to[bend right=22] (bc2);
\draw[zero] (cd2) to[bend right=22] (ac2);
\draw[zero] (ab2.east) to[out=-5,in=170] (v2.north west);
\draw[zero] (bc2) -- (v2);
\draw[zero] (ac2.east) to[out=5,in=190] (v2.south west);
\draw[flow] (o2) -- node[cost,above,pos=.50] {$1$} (ab2);
\draw[flow] (ab2) -- node[cost,above] {$1$} (bc2);
\draw[flow] (bc2) -- node[cost,right,pos=.50] {$1$} (cd2);
\draw[flow] (o2) -- node[cost,below,pos=.50] {$2$} (ac2);
\draw[flow] (ac2) -- node[cost,below] {$1$} (cd2);
\draw[flow] (cd2) -- node[cost,below,pos=.52] {$0$} (v2);
\end{tikzpicture}}
\end{minipage}
\caption{Auxiliary graphs for the two optional intervals, displayed side by side. Each vertex labelled by a request represents its identity. Solid arcs carry positive LP flow in the illustrated solution and show their costs; dashed arcs have zero flow. Each graph includes its direct root-to-terminal arc.}\label{fig:auxiliary}
\end{figure}

A nonforced request $r_{XY}$ belongs to $S_j$ precisely when
\[
\Delta_{r_{XY}}^j
=d_{u_jX}+d_{XY}+d_{Yv_j}-t_j^{\mathrm{base}}\le B_j.
\]
Here $B_1=B_2=0$, while the first interval goes from $o$ to $C$
and the second from $A$ to $D$. Their excesses are calculated below;
all displayed distances are coordinate differences along the line.
\begin{center}
\small
\begin{tabular}{@{}lll@{}}
\toprule
Request & First interval $o\to C$ & Second interval $A\to D$ \\
\midrule
$r_{AB}$ & $1+1+1-3=0$ & $0+1+2-3=0$ \\
$r_{BC}$ & $2+1+0-3=0$ & $1+1+1-3=0$ \\
$r_{AC}$ & $1+2+0-3=0$ & $0+2+1-3=0$ \\
$r_{CD}$ & $3+1+1-3=2$ & $2+1+0-3=0$ \\
$r_{CA}\in H$ & $3+2+2-3=4$ & $2+2+3-3=4$ \\
\bottomrule
\end{tabular}
\end{center}
The forced request is excluded
from every $S_j$ regardless of its excess. The nonforced requests
whose excess is zero are therefore
\[
S_1=\{r_{AB},r_{BC},r_{AC}\},\qquad
S_2=\{r_{AB},r_{BC},r_{AC},r_{CD}\}.
\]
The difference is $r_{CD}$: it costs two extra time units in the
first interval but no extra time in the second. Membership in $S_j$
means only that a request can be served \emph{individually} within
that interval's budget; it does not assert that all members of $S_j$
can be served simultaneously. Figure~\ref{fig:auxiliary} shows the complete graphs, including the formal roots $o_j$ and terminals $v_j^\dagger$. Solid arcs will carry positive flow in the LP solution described below; dashed arcs are available but carry zero flow in that solution. Labels on solid arcs are costs, not flow values, and dashed-arc costs are still given by the preceding arc-cost definition.

In the first interval, consider the two root-to-terminal paths

\[
\begin{gathered}
o_1\xrightarrow{\,2\,}r_{AB}\xrightarrow{\,1\,}r_{BC}\xrightarrow{\,0\,}v_1^\dagger, \\
o_1\xrightarrow{\,3\,}r_{AC}\xrightarrow{\,0\,}v_1^\dagger.
\end{gathered}
\]

The first arc to $r_{AB}$ costs two: one unit of empty travel from $o$ to $A$ and one unit of service. The next service starts at $B$, where the previous one finishes; after $r_{BC}$ the server is already at $C$. Both paths therefore have duration three. Their configurations are $P_1=(r_{AB},r_{BC})$ and $Q_1=(r_{AC})$, with revenues seven and five, respectively.

In the second interval, the corresponding paths are

\[
\begin{gathered}
o_2\xrightarrow{\,1\,}r_{AB}\xrightarrow{\,1\,}r_{BC}\xrightarrow{\,1\,}r_{CD}\xrightarrow{\,0\,}v_2^\dagger, \\
o_2\xrightarrow{\,2\,}r_{AC}\xrightarrow{\,1\,}r_{CD}\xrightarrow{\,0\,}v_2^\dagger.
\end{gathered}
\]

Again both durations are three. Their configurations are $P_2=(r_{AB},r_{BC},r_{CD})$ and $Q_2=(r_{AC},r_{CD})$. Since $B_1=B_2=0$, these complete paths are configurations of zero excess.

To illustrate the fractional solution, choose weight $1/2$ on each of the two paths in each interval, and let $x^j$ be the sum of their weighted arc-incidence vectors. Take

\[
\begin{gathered}
z_\alpha^1=z_\alpha^2=\frac12\quad\bigl(\alpha\in\{r_{AB},r_{BC},r_{AC}\}\bigr), \\
z_{r_{CD}}^2=1.
\end{gathered}
\]

The formal-terminal coverage is one in both intervals. Each of $r_{AB},r_{BC},r_{AC}$ has total coverage one across the two intervals; $r_{CD}$ appears only in the second. Both interval costs equal three, so all preflow, cut, cost, and cross-interval constraints hold. The LP objective is

\[
\begin{gathered}
U=w_{AB}+w_{BC}+w_{AC}+w_{CD}=4+3+5+3=15, \\
W_H=w_{CA}=2.
\end{gathered}
\]

Since every nonforced request has total LP coverage at most one, this fractional solution is optimal. Its paths are rooted out-trees with weights $1/2$, and their expansions preserve the same service orders.

The algorithm enumerates one full configuration per interval, also allowing direct travel. Among the four combinations using the displayed nonempty configurations, $(P_1,P_2)$ has union revenue twelve, $(P_1,Q_2)$ and $(Q_1,P_2)$ each have revenue seventeen, and $(Q_1,Q_2)$ has revenue ten. These totals include the forced request $r_{CA}$ and count every request identity only once. For example, in $(P_1,P_2)$ the second occurrences of $r_{AB}$ and $r_{BC}$ are traversed empty rather than rewarded again.

Selecting $(P_1,Q_2)$ gives the service order

\[
(r_{AB},\ r_{BC},\ r_{CA},\ r_{AC},\ r_{CD}).
\]

The server first drives empty from $o$ to $A$, then serves the five requests in this order, ending at $D$. The resulting duration and revenue are

\[
\begin{gathered}
1+1+1+2+2+1=8=T, \\
W=4+3+2+5+3=17.
\end{gathered}
\]

\section*{CRediT authorship contribution statement}
Yong Chen initiated the study of the problem. Junhui Ye, Yong Chen, and
Zhi-Zhong Chen jointly developed and analyzed an initial
$2/3$-approximation algorithm for the weighted uniform-travel-time problem.
All three authors also contributed to the design and analysis of the improved
$(1-e^{-1/2}-\varepsilon)$-approximation algorithm for the general
symmetric-travel-time case, as well as to the inapproximability result.
All three authors carefully reviewed and verified the mathematical arguments
and proofs presented in the manuscript.

\section*{Acknowledgments}
The authors began this research independently and developed an initial
$2/3$-approximation algorithm for the weighted uniform-travel-time problem.
We thank ChatGPT (OpenAI) for its assistance in the subsequent exploration
and analysis of the approximation algorithm for the general weighted setting
and the inapproximability result.

\section*{Funding}
\emph{This study was funded by the National Natural Science Foundation of China (Grants 12471301, 12401422).}

\section*{Declaration of competing interest}
\emph{The authors declare that they have no known competing financial interests or personal relationships that could have appeared to influence the work reported in this paper.}

\section*{Data availability}
\emph{The paper presents theoretical algorithms and proofs and does not rely on an empirical dataset.}

\section*{Declaration of generative AI and AI-assisted technologies in the manuscript preparation process}
During the development of this research and the preparation of the manuscript,
the authors used ChatGPT (OpenAI) to explore proof strategies, suggest candidate
lemmas, organize mathematical arguments, and improve the exposition.
The authors carefully reviewed and verified the AI-assisted material and take
full responsibility for the content and correctness of all mathematical
statements and proofs presented in this paper.

\end{document}